\documentclass[aps,prl,reprint,twocolumn,superscriptaddress,floatfix,nofootinbib,longbibliography]{revtex4-2}
\usepackage{graphicx,amsmath,amsfonts,amssymb,amsthm,xr}
\usepackage{epsfig,amsmath,amssymb,color,dsfont,upgreek,physics}
\usepackage{mathrsfs}
\usepackage{mathtools}
\usepackage{adjustbox}
\usepackage{bbold}
\usepackage{float}
\usepackage[caption=false]{subfig}
\usepackage{booktabs}
\newcommand{\rmd}{{\rm d}}
\usepackage[bookmarks=true,colorlinks,linkcolor=OrangeRed,urlcolor=NavyBlue,citecolor=RoyalBlue]{hyperref}
\usepackage[capitalize]{cleveref}
\usepackage[dvipsnames]{xcolor}
\usepackage{orcidlink}

\usepackage{graphicx}
\usepackage{dcolumn}
\usepackage{bm}
\usepackage{color}

\definecolor{mypurple}{rgb}{0.49,0.18,0.56}

\newcommand{\Zt}{\mathbb{Z}_2}
\newcommand{\rr}{\mathbf{r}}

\usetikzlibrary{arrows.meta}
\usepackage{changes}
\usetikzlibrary{quantikz2}
\usepackage{helvet}
\usepackage[tracking=true]{microtype}
\SetTracking{encoding=*}{90} 

\begin{document}

\preprint{}

\title{Observing many-body dynamics of a \texorpdfstring{$3{+}1$D}{3+1D} lattice gauge theory on a quantum computer}

\author{Umberto Borla${}^{\orcidlink{0000-0002-4224-5335}}$}
\thanks{These authors contributed equally to this work.}
\affiliation{Max Planck Institute of Quantum Optics, 85748 Garching, Germany}
\affiliation{Department of Physics and Arnold Sommerfeld Center for Theoretical Physics (ASC), Ludwig Maximilian University of Munich, 80333 Munich, Germany}
\affiliation{Munich Center for Quantum Science and Technology (MCQST), 80799 Munich, Germany}

\author{Naïm E.~Mackel${}^{\orcidlink{0000-0001-7902-570X}}$}
\thanks{These authors contributed equally to this work.}
\affiliation{Department of Physics and Arnold Sommerfeld Center for Theoretical Physics (ASC), Ludwig Maximilian University of Munich, 80333 Munich, Germany}
\affiliation{Munich Center for Quantum Science and Technology (MCQST), 80799 Munich, Germany}

\author{Kaidi Xu${}^{\orcidlink{0000-0003-2184-0829}}$}
\thanks{These authors contributed equally to this work.}
\affiliation{Max Planck Institute of Quantum Optics, 85748 Garching, Germany}
\affiliation{Department of Physics and Arnold Sommerfeld Center for Theoretical Physics (ASC), Ludwig Maximilian University of Munich, 80333 Munich, Germany}
\affiliation{Munich Center for Quantum Science and Technology (MCQST), 80799 Munich, Germany}

\author{Sheng-Hsuan Lin${}^{\orcidlink{0000-0002-8599-0378}}$}
\affiliation{Quantinuum, Leopoldstr.~180, 80804 Munich, Germany}

\author{Kevin H\'emery${}^{\orcidlink{0000-0001-7086-593X}}$}
\affiliation{Quantinuum, Leopoldstr.~180, 80804 Munich, Germany}

\author{Henrik Dreyer${}^{\orcidlink{0000-0002-1480-6406}}$}
\affiliation{Quantinuum, Leopoldstr.~180, 80804 Munich, Germany}

\author{Enrico Rinaldi${}^{\orcidlink{0000-0003-4134-809X}}$}
\affiliation{Quantinuum, Partnership House, Carlisle Place, London SW1P 1BX, UK}
\affiliation{RIKEN Center for Quantum Computing (RQC), RIKEN, Wako, Saitama 351-0198, Japan}
\affiliation{School of Mathematical Sciences, Queen Mary University of London, Mile End Road, London, E1 4NS, UK}

\author{Jad C.~Halimeh${}^{\orcidlink{0000-0002-0659-7990}}$}
\email{jad.halimeh@lmu.de}
\affiliation{Department of Physics and Arnold Sommerfeld Center for Theoretical Physics (ASC), Ludwig Maximilian University of Munich, 80333 Munich, Germany}
\affiliation{Max Planck Institute of Quantum Optics, 85748 Garching, Germany}
\affiliation{Munich Center for Quantum Science and Technology (MCQST), 80799 Munich, Germany}

\begin{abstract}
Spatial dimensionality determines which excitations can emerge in quantum many-body systems and how extended objects decay.
Advancing large-scale quantum simulations of real-time lattice gauge dynamics from $1{+}1$D and $2{+}1$D~\cite{Farrell2024Hadron,Cochran2025Strings,Xu2026Glueballs} to $3{+}1$D, however, has remained a major challenge.
Here we simulate a $3{+}1$D $\mathbb{Z}_2$ lattice gauge theory with dynamical matter on the \texttt{Quantinuum Helios} trapped-ion processor~\cite{Ransford2026Helios}.
We encode a periodic lattice of $4\times4\times2$ matter sites in $96$ link qubits.
By parallelizing four- and six-body interactions, we schedule $512$ two-qubit gates in $16$ layers per additional time step, a depth independent of lattice volume.
In this theory, electric strings can end on point charges, whereas magnetic flux forms loops that bound surfaces called membranes~\cite{Hamma2005Membranes,Reiss2019ToricCode}.
To probe the role of excitation geometry, we quench a toric-code ground state, matching the energies and local amplitudes for creating charge pairs and elementary flux loops.
We observe that electric strings partly regain the length they initially lose while magnetic membranes do not recover, a fundamentally $3{+}1$D asymmetry.
In our $2{+}1$D control, where both charges and fluxes are pointlike~\cite{Somoza2021Duality}, electric and magnetic strings shrink and regrow together.
In separate quenches exploring the confined and Higgs regimes, we observe signatures of string breaking by charge-pair creation and of membrane puncturing by flux-loop nucleation, a decay channel absent in $2{+}1$D.
These experiments set a new benchmark for digital quantum simulation in the full $3{+}1$ dimensions of spacetime, opening a route to studying the thermal stability of topological order in quantum matter~\cite{Castelnovo2008Order} and providing lattice analogues of proposed decay mechanisms for cosmic strings and domain walls~\cite{Kibble1982,Preskill1993Defects}.
\end{abstract}

\date{\today} 
\maketitle

\textbf{Introduction.---} Nature is fundamentally $3{+}1$D, and incorporating all three spatial dimensions in quantum simulations is crucial to understanding its phenomena. Excitations of quantum many-body systems come in different geometric forms, from point-like particles to strings and membranes, and their dimensionality constrains how they propagate and decay.
A string of reversed spins can confine two domain walls in a $1$d Ising magnet~\cite{Woodland2023Confinement,Verdel2020StringBreaking}, much as a tube of color flux confines a quark and an antiquark in quantum chromodynamics~\cite{Wilson1974,Bali2005}.
In both cases, the string can break by creating a pair of pointlike excitations at its new ends.
This mechanism underlies string models of hadronization in high-energy collisions~\cite{Andersson1983Lund,Bauer2026Hadronization}.
A domain wall, itself pointlike in a $1$d magnet, forms a line in $2$d and a surface, or membrane, in $3$d~\cite{Hubert1998MagneticDomains}. Puncturing a membrane under tension releases energy in proportion to the area removed, but creates a loop whose energy cost grows with the perimeter of the hole~\cite{Preskill1993Defects}.

\begin{figure*}[t!]
    \includegraphics[width=\linewidth]{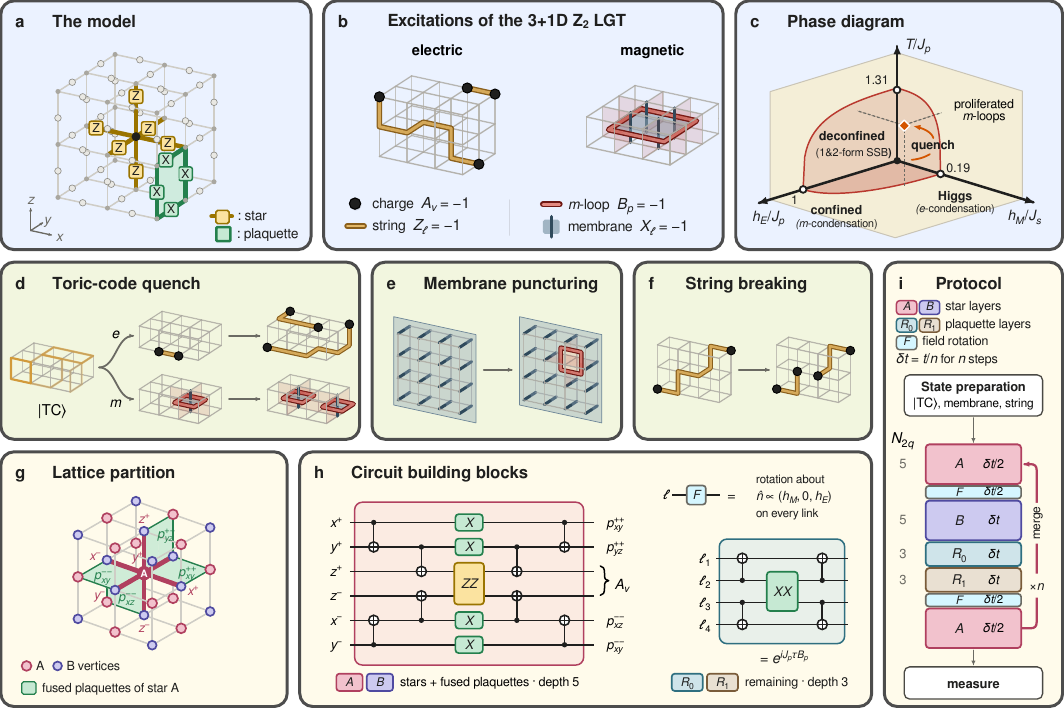}
    \caption{\textbf{Summary of the model, quenches, and quantum circuits discussed in the main text.} \textbf{\textsf{a}},~A schematic representation of the system, a $\Zt$ LGT with Ising matter in three spatial dimensions, and its star and plaquette many-body operators. \textbf{\textsf{b}},~The elementary gauge-invariant excitations are point-like $e$-charges connected by electric strings, and one-dimensional $m$-loops which form the boundaries of two-dimensional magnetic membranes. \textbf{\textsf{c}},~Finite temperature phase diagram of the model \cref{eq:TC_field}, where the different phases are classified in terms of the emergent electric and magnetic higher-form symmetries. \textbf{\textsf{d-f}},~Illustration of the three quenches which form the core of our quantum simulation experiment. We probe the different character of $e$ and $m$ excitations after symmetric quenches of the toric code ground state, and the dynamics of magnetic membranes and electric strings. \textbf{\textsf{g}},~Illustration of the construction used to efficiently implement a Trotter step corresponding to the unitary evolution with Hamiltonian \cref{eq:TC_field}, for the A bipartition of the lattice. \textbf{\textsf{h}},~Building blocks used to construct the full quantum circuit. Given an A site, one can implement its star operator and four of its neighboring plaquettes through a depth-5 sequence of 2-qubit gates. The same is done on the B bipartition, contributing the remaining stars and four more plaquettes. The leftover plaquettes have to be implemented with two additional depth-$3$ steps at the end of each partition. \textbf{\textsf{i}}, Illustration of the protocol used to simulate real-time evolution consisting of $n$ Trotter steps.}
    \label{fig:fig1}
\end{figure*}

Lattice gauge theories (LGTs)~\cite{KogutSusskind1975} provide a natural setting for studying how the geometry of excitations changes with spatial dimensionality. In the $2{+}1$D $\mathbb{Z}_2$ LGT with dynamical Ising matter~\cite{FradkinShenker1979,Trebst2007Breakdown,Tupitsyn2010Multicritical,Somoza2021Duality} electric and magnetic strings are related by duality~\cite{Somoza2021Duality} and end on $e$ and $m$ particles, respectively~\cite{Kitaev2003Anyons,
Semeghini2021SpinLiquids}.
In $3{+}1$D, $e$-particles remain point-like, whereas magnetic fluxes form closed loops bounding membranes~\cite{Wegner1971Duality,Creutz1980Phase,Hamma2005Membranes,Reiss2019ToricCode} (Fig.~\ref{fig:fig1}\textbf{a},\textbf{b}).
In the $3$d toric code, a paradigmatic model of a
$\mathbb{Z}_2$ quantum spin liquid~\cite{Savary2017SpinLiquids},
separating two charges costs no additional energy, whereas
extending a flux loop costs energy in proportion to the added
length~\cite{Reiss2019ToricCode}.
How does the geometry of these excitations shape the dynamics
of electric strings and magnetic membranes when a charge pair
and an elementary flux loop cost the same energy to create?

Following quantum many-body dynamics in real time is a major challenge for classical computation and a natural application of quantum simulation~\cite{Feynman1982,Lloyd1996Universal,Georgescu2014Simulation,Alexeev2021Discovery}.
The sign problem severely limits real-time Monte Carlo
simulations~\cite{Alexandru2016RealTime,Banuls2020LatticeMethods}, and entanglement growth rapidly increases the cost of tensor-network simulations~\cite{Orus2014TensorNetworks,Paeckel2019TimeEvolution}.
Although the toric-code ground state we prepare admits an efficient classical description in terms of stabilizers~\cite{Aaronson2004Stabilizer}, this description generally breaks down as the state evolves after the quench~\cite{Bravyi2016Clifford}. 

These challenges have motivated quantum simulators as a complementary venue for exploring LGT dynamics \cite{Ciavarella2021Trailhead,Bauer2023,DiMeglio2024,Halimeh2025ColdAtom,Halimeh2025OutOfEquilibrium}. In $1{+}1$D LGTs, quantum simulators have resolved pair creation~\cite{Martinez2016,Klco2018Schwinger,Ciavarella2025Heavy} and string breaking~\cite{De2024}, tested gauge invariance~\cite{Yang2020Gauge}, and tracked thermalization~\cite{Zhou2022Thermalization,deJong2022Thermalization}.
Experiments have also probed the propagation of a single hadron~\cite{Farrell2024Hadron}, meson collisions~\cite{Schuhmacher2025Scattering,Davoudi2026Scattering} and dynamical freeze-out after quasiparticle scattering~\cite{Xiang2025Scattering}.
A related experiment in $1{+}1$D Ising field theory found evidence for inelastic particle production~\cite{Farrell2026Scattering}.
In $2{+}1$D, experiments have coupled gauge fields to matter on single plaquettes~\cite{Meth2025Qudit,Liegener2026StringBreaking} and resolved transverse fluctuations and breaking of strings on extended lattices~\cite{Cochran2025Strings,GonzalezCuadra2025,Cobos2025Stringy,Xu2026Glueballs,Joshi2026Strings,Gandon2026StringDynamics,Stelea2026Nonperturbative,Ciavarella2026Adjoint,Ali2026LoopDynamics,Roy2026AncillaFree}.

In $3{+}1$D, strings can fluctuate in two transverse directions.
Tree tensor network calculations show how string deformations compete with pair production in strongly coupled lattice quantum electrodynamics~\cite{Zwolfer2026}.
In the magnetic sector of the $\mathbb{Z}_2$ theory, the extra dimension opens a new decay channel. A membrane can lose area by nucleating a flux loop in its interior. The increased coordination of the cubic lattice poses a considerable challenge for the efficient compilation of digital quantum simulations~\cite{Bender2018,PhysRevD.102.094501,Illa2025Hyperhoneycomb}. On a periodic cubic lattice, each link is shared by four plaquettes rather than two, while each star operator acts on six links rather than four. The resulting overlap between multiqubit interactions complicates their decomposition into elementary gates and limits straightforward parallelization. On processors with restricted connectivity, mapping the lattice interactions onto the underlying hardware can introduce additional SWAP gates, further reducing the accessible evolution time before noise obscures the dynamics~\cite{10.1145/3297858.3304023}. Efficient simulation in three spatial dimensions therefore calls for a compilation strategy that exploits the algebraic structure of the Hamiltonian and the geometry of the lattice to minimize both circuit depth and two-qubit gate count.

Here we simulate a $3{+}1$D $\mathbb{Z}_2$ LGT with dynamical matter on the \texttt{Quantinuum Helios} trapped-ion quantum computer~\cite{Ransford2026Helios}.
Using Gauss's law, we encode a periodic lattice of $4\times4\times2$ matter sites in $96$ link qubits.
All-to-all connectivity eliminates the need for SWAP gates.
We extend the circuit construction of Ref.~\cite{Xu2026Glueballs} to implement six-body vertex terms and neighboring four-body plaquette terms with the same entangling gates.
Each additional Trotter step requires $512$ two-qubit gates in $16$ layers, a depth independent of lattice volume.
Including state preparation, our four-step circuit on $96$ qubits contains $2{,}387$ two-qubit gates in $77$ layers.

We track both the extended objects and their boundaries in three quench protocols.
Starting from a toric-code ground state, we switch on the electric and matter couplings (Fig.~\ref{fig:fig1}\textbf{c},\textbf{d}), matching the energy costs and local amplitudes for creating charge pairs and elementary flux loops.
We interleave measurements in the electric and magnetic bases shot by shot.
In $3{+}1$D, the normalized charge and flux densities extracted after error mitigation initially rise together. The charge density then levels off as the flux density falls.
We show that after an initial decrease in both string length and membrane area, the strings regain nearly half the length they lost while the membranes do not recover.
This contrast is visible in the single-link data before extrapolation to zero noise.
In a companion $2{+}1$D experiment, we observe electric and magnetic strings shrink and regrow together.

In the other two protocols, we prepare an individual membrane or string on an open lattice and study how its stored energy can create new boundaries (Fig.~\ref{fig:fig1}\textbf{e},\textbf{f}).
When removing one face releases just enough energy to create a flux loop around it, we observe a sustained loss of membrane area as the total flux length grows, consistent with resonant puncturing.
At lower tension, we measure a similar final flux length, yet the membrane area returns close to its initial value, with much of the surface outside the original plane.
For a string between two static charges, we observe transverse deformations and enhanced charge production along the initial string.
These processes provide lattice analogues of proposed decay mechanisms for cosmic strings and domain walls~\cite{Kibble1982,Preskill1993Defects}.

\textbf{Model and phase diagram.---}
We consider the $3+1$D $\mathbb{Z}_2$ LGT with Ising matter~\cite{FradkinShenker1979}. In this model Gauss's law can be used to encode the dynamical Ising charge at each vertex in the surrounding gauge fields, as detailed in \ref{supsec:z2_lgt}. This leaves one qubit degree of freedom per link, and the resulting Hamiltonian is 
\begin{align}
    \hat{H}{=}{-}J_s\sum_{s} \hat{A}_{s} {-} J_{p}\sum_{p} \hat{B}_{p}  {-}  \sum_{\rr,\eta}\big(h_{E} \hat{Z}_{\rr,\eta} {+} h_{M} \hat{X}_{\rr,\eta}\big).
    \label{eq:TC_field}
\end{align}
The six-body star and four-body plaquette terms $\hat{A}_{s} = \prod_{i\in s} \hat{Z}_{i}$ and $\hat{B}_{p} = \prod_{i \in p} \hat{X}_{i}$ represent the product of Pauli operators over the links $i$ emanating from a vertex $s$ and bounding a plaquette $p$, respectively. The $\Zt$ electric field $\hat{Z}_{\rr,\eta}$ and the ``minimal coupling'' $\hat{X}_{\rr,\eta}$, with strengths $h_E$ and $h_M$, govern the gauge and matter fluctuations respectively. In this formulation, Gauss's law is exploited to remove the Ising matter fields, so that every state in the $2^{N_\text{links}}$-dimensional Hilbert space is physical and gauge invariant. Defects of the star operator $\hat A_s=-1$ correspond to dynamical $\Zt$ charges.

In two spatial dimensions, an exact electric–magnetic duality relates the electric and magnetic sectors upon exchanging the corresponding couplings. In the three-dimensional model studied here, this equivalence is absent, as reflected in the different geometries of the excitations. In the \(\hat Z\) basis, links with $\hat Z_\ell=-1$ correspond to electric string configurations. Their boundaries are vertices with $\hat A_s=-1$, corresponding to pointlike electric charges. In the $\hat X$-basis, each link with $\hat X_\ell=-1$ corresponds to a plaquette of the dual lattice that intersects it perpendicularly. These dual plaquettes form membranes whose boundaries are magnetic flux loops on dual links. Each segment of a flux loop pierces a $\hat B_p=-1$ plaquette of the original lattice. For example, a single link with $\hat X_\ell=-1$ in an otherwise $\hat X_\ell=+1$ configuration corresponds to one elementary membrane plaquette bounded by a flux loop of length four. In the following, we use the \(\hat Z\) and \(\hat X\) bases to represent electric string and magnetic membrane configurations as product states.  

In the absence of external fields ($h_E=h_M=0$), the model reduces to the $3$d toric code, whose Hamiltonian is invariant with respect to a 2-form magnetic symmetry generated by Wilson loop operators $\hat W(\Gamma)=\prod_{\ell\in \Gamma}\hat X_\ell$, and 1-form electric symmetry generated by closed magnetic membranes $\hat M(\tilde\Sigma)=\prod_{\ell\perp \tilde\Sigma}\hat Z_\ell$, where $\tilde\Sigma$ is a closed surface on the dual lattice and $\ell\perp\tilde\Sigma$ denotes the links piercing it. These remain exact symmetries for $h_E=0$ and $h_M=0$ respectively. On manifolds with non-trivial topology, closed loop and membrane operators can be chosen to be non-contractible. Analogously to $2$d, there is one non-contractible Wilson loop for each cycle of the torus, which we will denote as $\hat W_x,\hat W_y,\hat W_z$. Magnetic operators generalize to membranes wrapping around two of the three directions, denoted by $\hat H_{xy}, \hat H_{yz}$, and $\hat H_{zx}$. 
 
Similarly to $2$d, the zero temperature phase diagram of the model consists of a deconfined phase which includes the toric code fixed point, and smoothly connected strong coupling regimes denoted as ``Higgs'' and ``confined'' at $h_M\gg h_E,J_p,J_s$ and $h_E\gg h_M,J_p,J_s$ respectively. At $h_M=0$ the model reduces to a pure $\Zt$ LGT, which is self-dual (see \ref{supsec:z2_lgt} for details) and has a first order confinement transition at $h_E=J_p$. Conversely, at $h_E=0$, the model is dual to the $3$d transverse-field Ising model, so that the deconfined-Higgs transition, located at $h_M/J_s\approx 0.19$, is continuous. In \ref{supsec:z2_lgt} we provide details on the finite temperature phase diagram. In contrast to $2$d, the magnetic sector stays ordered up to a critical temperature $T_c$. Loop-like $m$-excitations have a cost proportional to their length, and cannot proliferate at low temperature. In the electric sector, on the other hand, charges proliferate at any $T>0$. 

\begin{figure*}[ht!]
    \includegraphics[width=\linewidth]{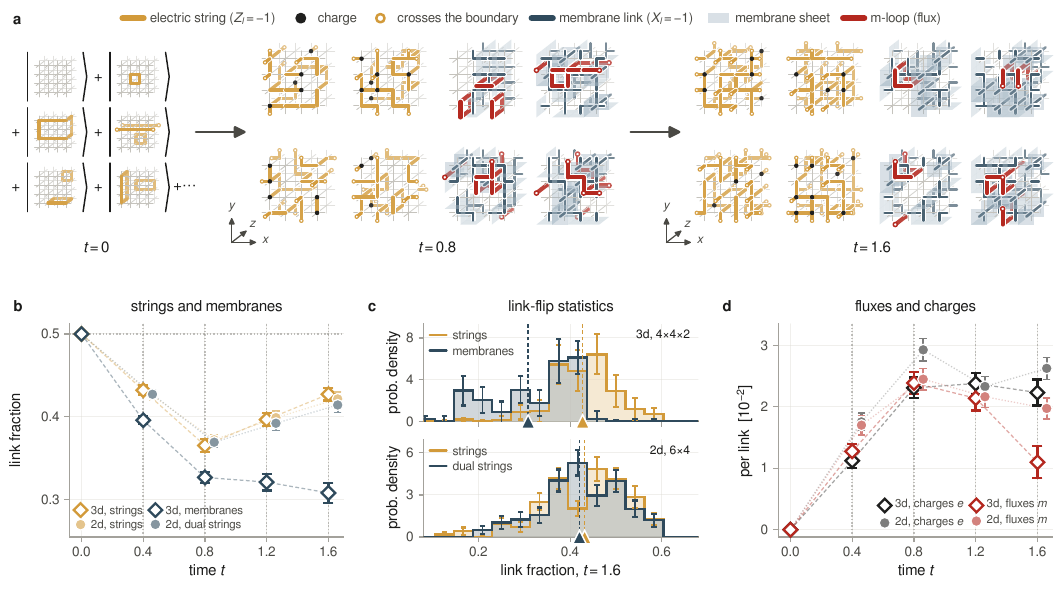}
    \caption{\textbf{Dynamics of charges and fluxes in a $3+1$D $\mathbb{Z}_2$ LGT}. Starting from the $3+1$D toric code ground state on a $4\times4\times2$ torus, we quench it to $J_s=1$, $J_p=0.5$ and $h_E=h_M=0.3$, which set equal energy gaps for the elementary charge and flux excitations. Results for a $2+1$D $6\times4$ torus are shown for comparison. Hardware data are obtained by taking snapshots in the electric and magnetic basis at each stroboscopic time $t_n=n\,\delta t$, with $\delta t=0.4$, adopting the zero-noise extrapolation scheme explained in \ref{supsec:Hard-Circ}. \textbf{\textsf{a}},~Initial state (left) and hardware snapshots showing charges, fluxes, strings, and membranes at the intermediate and final stroboscopic times $t_2=0.8$ and $t_4=1.6$ respectively. \textbf{\textsf{b}},~Expectation values for the number of flipped (eigenvalue $-1$) $\hat X$ and $\hat Z$ link operators, associated with the total area of magnetic membranes and total length of electric strings respectively. In the initial state only closed loops and membranes exist, and open configurations form dynamically as a consequence of the production of charges and fluxes. \textbf{\textsf{c}},~Histograms of the number of flipped links per snapshot at the latest stroboscopic time $t_{4}=1.6$, related to the total length and area of strings and membranes respectively. The highlighted average values correspond to the last points in panel (b). \textbf{\textsf{d}},~Normalized charge and flux excitation density, measured by the number of violated star and plaquette stabilizers respectively. After a normalization that accounts for geometric factors (see \ref{supsec:norm} for details), the initial response of the two observables is the same. At intermediate times an asymmetry arises, which we attribute to the different geometry of $e$ and $m$ excitations.}
    \label{fig:TC_quench}
\end{figure*}

\begin{figure*}[t!]
    \includegraphics[width=\linewidth]{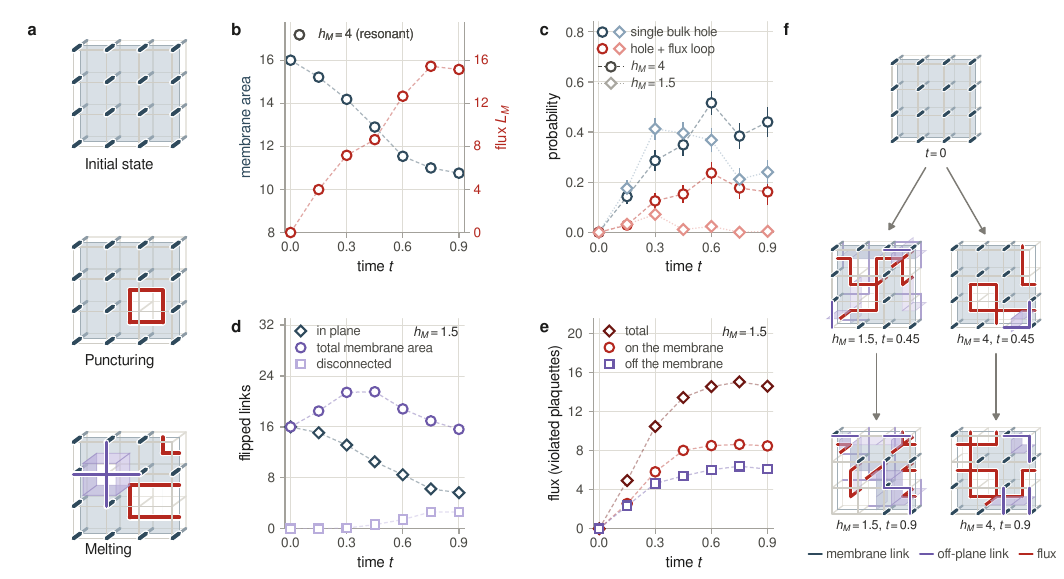}
    \caption{\textbf{Membrane dynamics in a $3+1$D $\mathbb{Z}_2$ LGT}. Starting from an initial state containing a magnetic membrane, we show results for quenches to $h_E=J_s=J_p=1$ and two different values of $h_M$, corresponding to puncturing and melting of the membrane. Hardware data are obtained by taking $200$ snapshots in the $\hat X$ (magnetic) basis at each stroboscopic time $t_n=n\,\delta t$, with $\delta t=0.15$. \textbf{\textsf{a}},~Illustrations of the pre-quench state, of puncturing through the formation of a minimal magnetic loop, and of melting of the membrane through multiple concurrent processes. \textbf{\textsf{b}},~Total membrane area (blue), measured by the number of flipped links in the $\hat X$-basis and total length of magnetic flux loops (red), measured by the number of flipped plaquettes. \textbf{\textsf{c}},~Probability of finding a single hole, or a hole bounded by exactly one minimal loop, in the bulk of the membrane. \textbf{\textsf{d}},\textbf{\textsf{e}},~Different processes showing the increased mobility and melting of the magnetic membranes at $h_M=1.5$. \textbf{\textsf{f}},~Snapshots obtained from a $\hat X$ basis measurement at the intermediate and final stroboscopic times, illustrating the distinct regimes. Dark blue denotes flipped links in the membrane plane, and purple denotes flipped links off the plane. Red segments are magnetic flux loops piercing violated plaquettes.  Magnetic membranes are shown as shaded surfaces, blue for the initial membrane plane and purple when out of this plane. Flux lines run along the membrane's boundaries and, in a finite geometry, can terminate on the boundaries of the lattice instead of closing.}
    \label{fig:membrane}
\end{figure*}

\textbf{Quantum circuit.---} The quantum circuit for each Trotter step follows a second-order product formula that splits the commuting stabilizer terms into four partitions. The single-qubit field terms are combined into one exact rotation per link,
\begin{equation}
\hat U_V(\delta t)=\prod_\ell e^{i\delta t(h_E \hat Z_\ell+h_M \hat X_\ell)},
\end{equation}
applied twice per step. The stabilizer partitions exploit a checkerboard coloring of the vertices into sublattices $A$ and $B$. For each color, two layers of CNOTs map every six-body star of that color onto a one- or two-body $Z$ rotation, natively available on the device. The same CNOT layers map half of the $xy$ plaquettes, together with alternating layers of $xz$ and $yz$ plaquettes, onto two-body $X$ rotations, so that the two colors together cover all $xy$ plaquettes. All rotations are applied in parallel and the CNOTs are undone, giving two-qubit depth 5 per color. The remaining plaquettes form two link-disjoint batches, each implemented by a CNOT--$XX$--CNOT structure at depth 3. We denote by $\hat U_A(\tau)$ and $\hat U_B(\tau)$ the evolution for a time $\tau$ under the stars of sublattice $A$ ($B$) together with the plaquettes mapped by the same CNOT layers, and by $\hat U_{R_0}(\tau)$ and $\hat U_{R_1}(\tau)$ the evolution under the two remaining plaquette batches (see \cref{fig:fig1}\textbf{g},\textbf{h}). Since all terms within a partition commute, each of these unitaries is implemented exactly. The product formula is arranged symmetrically around the $A$ partition, i.e.
\begin{align}
    \hat U_\text{1step}=\hat U_A(\tfrac{\delta t}{2})\,\hat U_V(\tfrac{\delta t}{2})\,\hat U_B(\delta t) \hat U_{R_0}(\delta t)\times \nonumber \\ \hat U_{R_1}(\delta t)\,\hat U_V(\tfrac{\delta t}{2})\,\hat U_A(\tfrac{\delta t}{2}), 
\end{align}
so that the $A$ half-steps of consecutive steps merge: $n$ steps have two-qubit depth $5(n+1)+11n=16n+5$ instead of $21n$, independent of system size. Compared with Ref.~\cite{Xu2026Glueballs}, applying both fields as a single rotation and placing a star partition outermost reduces the leading Trotter error of charge creation, and hence of the charge density, substantially at equal step number. An analysis of the Trotter error and a comparison of different orderings in $\hat U$ are provided in \ref{supsec:trotter_analysis}. The Trotter step sizes differ between experiments and are listed in \cref{tab:circ-res2}: we use $n=4$ steps of $\delta t=0.4$ for the toric-code quenches, $n=6$ steps of $\delta t=0.15$ for the membrane dynamics, and $n=4$ steps of $\delta t=0.2$ for string breaking.

\begin{figure*}[t!]
    \includegraphics[width=\linewidth]{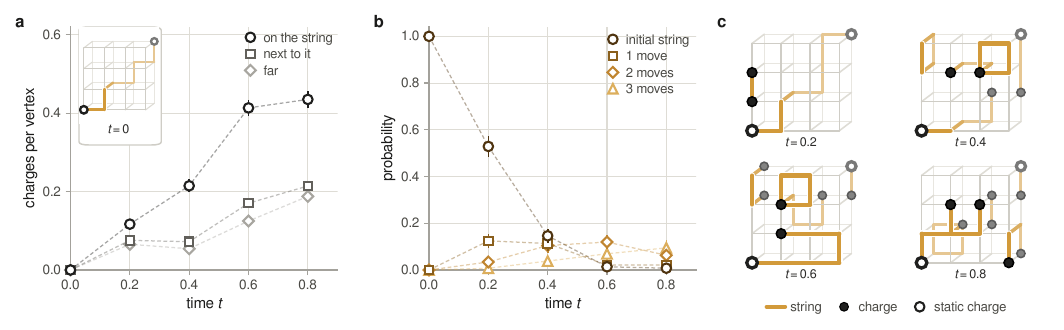}
    \caption{\textbf{String dynamics in a $3+1$D $\mathbb{Z}_2$ LGT}. Starting from the product-state string configuration shown in the inset, the resonance condition $h_E=2J_s$ favors string breaking through the creation of $\Zt$ charges. We show leakage-regressed hardware data obtained by taking $200$ snapshots in the $\hat Z$ (electric) basis at each stroboscopic time $t_n=n\,\delta t$, with $\delta t=0.2$. \textbf{\textsf{a}},~Charge densities at four different stroboscopic times. While hardware noise creates an excess of charges throughout the lattice, an excess of matter particles near the initial string signals string breaking. \textbf{\textsf{b}},~Probability for the system of being in the initial string, or in ``neighboring'' minimal strings up to a distance of $3$ plaquette moves from the original one. \textbf{\textsf{c}},~Examples of hardware snapshots at the $4$ different stroboscopic times, showing the initial string deformation, string breaking and charge proliferation.}
    \label{fig:string_breaking}
\end{figure*}

\textbf{Quenching the toric code.---}
Our first experiment is a direct dynamical probe of the asymmetry between electric and magnetic excitations of the $3$d toric code. Using an efficient state-preparation circuit we construct one of its eight degenerate ground states, namely $|\text{TC}_\text{w}^{+++}\rangle$, where the subscript and superscript indicate the eigenvalues $+1$ of the three non-contractible Wilson loops (see \ref{supsec:sectors} for details), and quench it to finite values of the electric and matter couplings $h_E$ and $h_M$. The long-time averaged behavior of observables is expected to approach the corresponding thermal ensemble values at an effective temperature determined by the quench energy. While the timescales accessible on the hardware device are shorter than the thermalization time, we can test whether the expectation values of observables already approach their asymptotic values. If we choose parameters in such a way that $e$-pairs and $m$ loops are excited equally, the differences in the observed dynamics can be attributed to their different structure once geometric factors are taken into account. To this end, we choose $J_s=1$, $J_p=0.5$ and $h_E=h_M=0.3$, so that the excitation gaps $\Delta_e=4J_s$ and $\Delta_m=8J_p$ are identical, and the amplitudes for processes that create them are also the same. In \ref{supsec:perturbation} we show analytically that, even on an infinite lattice, the electric string and magnetic membrane link fractions differ already at cubic order in the common field strength $h=h_E=h_M$ under continuous-time evolution. Our experiment probes this asymmetry in a regime beyond the reach of low-order perturbation theory, as shown by the failure of the fifth-order expansion at the largest times reached by the hardware runs. 

For the hardware runs we consider a periodic $4\times4\times2$ lattice, the largest experiment of the present work, and evolve the system for $4$ Trotter steps of size $\delta t=0.4$. The $96$ link degrees of freedom make use of nearly the full capacity of the Helios machine ($98$ qubits). The significant depth and number of two-qubit gates in the circuit make it susceptible to noise in the later Trotter steps. To address this, we combine zero-noise extrapolation (ZNE)
with a linear regression on the number of detected leakage
events, adapting the error-mitigation techniques of
Refs.~\cite{haghshenas2026digital,Granet:2025inp} (see \ref{supsec:Hard-Circ} for details). We note that, for this system size, the quenches are also classically challenging to simulate, partly due to the already high amount of entanglement in the initial toric code ground state. A discussion of different possible techniques is given in \ref{supsec:classical_sim}. All experiments in this section include a comparison with $2$d hardware runs, performed on a $6\times 4$ torus with the methods described in \cite{Xu2026Glueballs}. \cref{fig:TC_quench}\textbf{a} shows, at the intermediate and final stroboscopic times, typical snapshots of the full $3$d system in both the electric and magnetic basis, from which one can visualize the proliferation of charges and the corresponding immobility of fluxes. This stark asymmetry between the electric and magnetic sectors can be observed in \cref{fig:TC_quench}\textbf{b}: at later times, in particular, the string length recovers while the membrane area keeps decreasing. This is to be contrasted with $2$d, where $e$ and $m$ particles behave symmetrically when the ``equal gap'' condition $J_p=J_s=1$ is satisfied and $h_E=h_M=0.3$. In \cref{fig:TC_quench}\textbf{c} the difference between the two and three-dimensional cases is shown at the level of single-link observables histograms at the final stroboscopic time $t_\text{max}=1.6$. Finally, we want to directly compare the behavior of $e$ and $m$ excitations. In the formulation of \cref{eq:TC_field}, these are $6$-body and $4$-body observables associated with stars and plaquette defects respectively, and their detection is particularly affected by hardware noise. To this end, the ZNE and leakage regression schemes discussed in \ref{supsec:Hard-Circ} are crucial to obtain the correct physical picture. To properly compare the excitation production rates at short times, these need to be normalized to account for geometric factors. Details on how this is done are provided in \ref{supsec:norm}. \cref{fig:TC_quench}\textbf{d} shows how the normalized excitation densities $\tilde{n}_e$ and $\tilde{n}_m$ initially grow in tandem but separate at later times, with charges leveling off as fluxes decrease. Comparison of single-link and stabilizer observables with the thermal values at the energy of the toric-code state, computed with quantum Monte Carlo in \ref{supsec:qmc}, confirms the clear difference between the two sectors. The short time results are compatible with equilibration at later time. 

To conclude, the snapshots give access to the logical information stored in the prepared topological sector. In \ref{supsec:topo_dyn} we show that decoding recovers the $3$d non-contractible Wilson loops almost fully throughout the quench, whereas in $2$d they degrade by the final time. This is consistent with the smallest number of errors that can flip the decoded value, $2$ in $2$d against $4$ ($x$, $y$) and $8$ ($z$) in $3$d.

\textbf{Membrane dynamics.---} 
We consider now the dynamics of magnetic membranes. These are product states in the $\hat X$-basis, corresponding to quasi-eigenstates of the Hamiltonian deep in the Higgs phase, where $h_M\rightarrow \infty$. The vacuum here is given by the polarized state $|\rightarrow\rangle^{\otimes N}$, where $\hat X |\rightarrow\rangle = |\rightarrow\rangle$. Elementary excitations are isolated flipped links $\hat X|\leftarrow\rangle=-|\leftarrow\rangle$, interpreted as magnetic loops piercing the four flipped plaquettes sharing the link. Such a loop is the boundary of a minimal magnetic membrane perpendicular to the flipped link. An example of a non-minimal membrane of area $4$, delimited by a length-$8$ $m$-loop, is shown in \cref{fig:fig1}\textbf{b}. Acting on the vacuum with a star operator, on the other hand, creates a closed magnetic membrane, i.e. a cube whose faces are pierced by the flipped links. The same action can be used to deform an already existing membrane. Generically, an initial state consisting of a large connected membrane is highly energetic, and evolves in time through a number of different processes, which include puncturing and deformations mediated by the $\hat Z$ and star operators respectively. 

For our experiment we choose a three dimensional lattice with $4\times4\times2$ matter sites and open smooth boundaries, for a total of $64$ qubits. The initial membrane is obtained by flipping all the $16$ links in the $\hat z$ direction, as shown in \cref{fig:membrane}\textbf{a}. The four corner links touch $n_p=2$ plaquettes each, the eight edge links $3$, and four bulk links $4$. Removing one of them costs
  \begin{equation}
    \Delta E = 2\left(n_p J_p - h_M\right),
    \label{eq:resonances}
  \end{equation}
  so that the system can be tuned to three distinct resonance conditions $h_M = n_p J_p$, of
  which $h_M = 4J_p$ is the bulk one. If this is satisfied the initial state resonates with the ``punctured'' configuration sketched in \cref{fig:membrane}\textbf{a}, and we expect an increase in the single bulk-hole probability. To characterize the evolution, we compute the total membrane area $\mathcal{A}_\text{tot}$ defined as the number of flipped $\hat X$ links in each configuration, and the total magnetic flux $\mathcal{B}_\text{tot}=\sum_{\rr*}\langle \hat B_{\rr*} \rangle$. The latter is equivalent to the total length of magnetic loops bounding open membranes, i.e. $L_M^{\text{tot}}=(N_{\text{plaq}}-\mathcal{B}_\text{tot})/2$. An increase in area without a simultaneous production of magnetic loops corresponds to membrane deformations and breathing, while the opposite characterizes puncturing. Conveniently, both observables are experimentally accessible through a single readout in the $\hat X$ basis. The post-quench dynamics yield qualitatively distinct regimes depending on the value of the matter coupling. As $h_M \rightarrow \infty$ all the processes affecting the membrane are suppressed, and the dynamics is frozen. In the resonant case $h_M=4$, the decrease in $\mathcal{A}$ and the flux formation, shown in \cref{fig:membrane}\textbf{b}, indicate that the membrane starts to tear and deform. This regime is best characterized by the single puncture probability $\mathcal{P}_\text{1h}$, i.e. the sum of overlaps with basis states with exactly one hole at the center of the membrane, independently of what happens outside of it. This can be further refined by requiring that the hole is surrounded by precisely one minimal loop. As shown in \cref{fig:membrane}\textbf{c} at later times both observables attain the largest value in the resonant case, consistent with puncturing being the most relevant process. In the last case $h_M=1.5$ the weak matter coupling softens the membrane, and all the different processes contributing to the short-time dynamics cause the membrane to melt. Examples are shown in \cref{fig:membrane}\textbf{d},\textbf{e}. In the final state magnetic loops proliferate, and memory of the initial membrane is partly lost. 
  Finally, \cref{fig:membrane}\textbf{f} shows typical snapshots at the stroboscopic times $t_3=0.45$ and $t_\text{max}=0.9$, illustrating different membrane and loop configurations which characterize the melting and puncturing regimes.

\textbf{String breaking dynamics.---} We now turn our attention to the Trotterized dynamics of electric strings. In the confined regime $h_E\rightarrow \infty$ these become eigenstates of the Hamiltonian, defined by $\hat Z|\downarrow\rangle=-|\downarrow\rangle$ along a path $\gamma$ connecting two static or dynamical charges. In the formulation \eqref{eq:TC_field}, static charges are included by flipping the sign of $J_s$ on relevant sites. Deep in the confined phase strings undergo length-preserving oscillations in all three spatial dimensions under the action of the plaquette term. If the couplings are tuned to the resonance condition $h_E=2J_s$, however, the string can break through the production of dynamical $\Zt$ charge pairs whose energy cost is exactly compensated by flipping the corresponding link back to the $|\uparrow \rangle$ state. For this experiment, we set the couplings to $h_E=4$, $J_s=2$, $J_p=h_M=1$ and we place static $\Zt$ charges at the opposite corners of a $4\times4\times2$ system with open boundaries. After preparing an initial string connecting the static charges, of the shape shown in the inset of \cref{fig:string_breaking}\textbf{a}, through the application of single-qubit $\hat X$ gates on the appropriate links, we evolve it with hardware circuits corresponding to $4$ Trotter steps of size $\delta t=0.2$, up to a final time $t_\text{max}=0.8$. To detect string breaking, we consider first how the particle number evolves. This observable, however, involves spins on three to five different links and it is sensitive to hardware noise by construction, as any bit-flip in the $\hat Z$ basis corresponds to the creation of a charge pair. The relative particle densities on the string and far away from it, on the other hand, indicate whether an excess of particle production occurs in specific regions of the lattice, independently of the background. Spurious matter creation due to noise or Trotter errors occurs with equal probability everywhere, while matter creation on the electric string is enhanced and strictly related to the breaking of the string. This is shown in \cref{fig:string_breaking}\textbf{a}, where one can observe a significant excess in the charge density on the vertices touched by the initial string.

To study the string fluctuations, on the other hand, we define the weight of a string $\Gamma$ joining the two static charges as the total probability
\begin{equation}    
P_\Gamma(t)=\Big\langle\prod_{\ell\in\Gamma}\tfrac{1-\hat Z_\ell}{2}\Big\rangle,
\end{equation}
that is, the probability that all links of $\Gamma$ are found flipped, independently of the state of the remaining links. We group the strings into sets $\{\Gamma_k \}$ by the minimal number $k$ of plaquette moves that separate them from the initial string and plot the weight $\mathcal{P}_k=\sum_{\Gamma_k} P_{\Gamma_k}$ in \cref{fig:string_breaking}\textbf{b}, for $k = 0$ (the initial string), $1$, $2$ and $3$. The decay of $\mathcal{P}_0$, together with the rise of $\mathcal{P}_1$, $\mathcal{P}_2$ and $\mathcal{P}_3$ at progressively larger times, shows that the initial string deforms in both transverse directions through length-preserving plaquette moves. The sum $\sum_k \mathcal{P}_k$ itself also goes to zero, consistent with no configuration containing intact minimal strings surviving at late times. \Cref{fig:string_breaking}\textbf{c} shows representative snapshots of the system, taken from hardware data at different stroboscopic times. From them one can see examples of the initial string deformation, and of the breaking and charge proliferation at later times. The appearance of charge pairs away from the string with sizable probability has to be attributed to hardware noise, and at the later times a significant excess fraction is a consequence of Trotter error, see \ref{supsec:Hard-Circ} for details.

\textbf{Conclusions and outlook.---}
In this work we have simulated the real-time dynamics of a $3+1$D $\mathbb{Z}_2$ lattice gauge theory with dynamical matter on a trapped-ion quantum computer, using up to $96$ qubits. All-to-all connectivity allows us to compile each Trotter step into a circuit of two-qubit depth 16, independent of system size, by fusing the six-body star terms and most of the plaquettes into common entangling layers. We perform three distinct quench dynamics experiments, each probing a distinct feature of the model. Starting from the $3$d toric code ground state charge and flux excitations evolve differently, a direct test of the asymmetry between the electric and magnetic sectors in three spatial dimensions. In the second experiment we identify different dynamical regimes for the real-time dynamics of a magnetic membrane. This is punctured through the formation of small
magnetic loops if the matter coupling is tuned to a resonant value, whereas away from that value the membrane is either frozen or melts. Lastly, we extend the electric string breaking study of \cite{Xu2026Glueballs} to the $3$d case. The on-string creation of $\Zt$ pairs is accompanied by transverse oscillations of the string, showing fully $3$d dynamics. Our study constitutes the first full implementation of a $3+1$D LGT on a quantum computer. The toric code quenches, in particular, are done on a periodic $4\times4\times2$ system involving $96$ out of the $98$ qubits of the \texttt{Helios} hardware. The fully $3$d geometry, together with the large entanglement and non-stabilizerness generated during the dynamics, makes the quenches challenging to simulate classically with the conventional and the newly-established tensor-network algorithms. While other state-of-the-art methods can still do so, the quantum simulation experiment presented here constitutes a substantial advance in the application of quantum computers to the study of strongly correlated many-body systems.

\medskip

\footnotesize
\textbf{Acknowledgments.---}
U.B., N.E.M., K.X., and J.C.H.~acknowledge funding by the Max Planck Society, the Deutsche Forschungsgemeinschaft (DFG, German Research Foundation) under Germany’s Excellence Strategy – EXC-2111 – 390814868, and the European Research Council (ERC) under the European Union’s Horizon Europe research and innovation program (Grant Agreement No.~101165667)—ERC Starting Grant QuSiGauge. N.E.M.~and J.C.H.~acknowledge support by the Luxembourg National Research Fund (FNR) (AFR 2000043). J.C.H.~acknowledges the hospitality of the Aspen Center for Physics, which is supported by National Science Foundation grant PHY-2210452, while this paper was being completed. All experiments were run on \texttt{Quantinuum System Model H2} and \texttt{Quantinuum Helios} quantum computers, powered by \texttt{Honeywell}. We acknowledge the entire \text{Quantinuum} team for their
many contributions towards successful operation of these quantum computers. This work is part of the Quantum Computing for High-Energy Physics (QC4HEP) working group. 

\textbf{AI use disclosure.---} We acknowledge the use of generative AI tools from OpenAI (\texttt{ChatGPT-6.3 Astra}) and Anthropic (\texttt{Claude Fable 5.2}) to assist with code development and manuscript revision. The authors reviewed and verified the resulting code and text and take full responsibility for the final work.
\normalsize
\bibliography{biblio}

\normalsize

\clearpage
\pagebreak
\setcounter{equation}{0}
\setcounter{figure}{0}
\setcounter{table}{0}
\setcounter{page}{1}
\setcounter{section}{0}
\setcounter{secnumdepth}{2}
\makeatletter
\renewcommand{\theequation}{S\arabic{equation}}
\renewcommand{\thefigure}{S\arabic{figure}}
\renewcommand{\thesection}{S\arabic{section}}
\renewcommand{\thepage}{\arabic{page}}
\renewcommand{\thetable}{S\arabic{table}}
\vspace{0cm}
\normalsize
\onecolumngrid
\begin{center}
    \textbf{\large Supplemental Online Material for \\``Observing many-body dynamics of a \texorpdfstring{$3{+}1$D}{3+1D} lattice gauge theory on a quantum computer''}\\[5pt]
\end{center}

\section{Details on the $3+1$D $\Zt$ LGT}
\label{supsec:z2_lgt}
In this section we provide further details about the $\Zt$ gauge model defined by \cref{eq:TC_field}.

\paragraph{Eliminating the matter fields:} The model \cref{eq:TC_field} is equivalent to the Fradkin-Shenker Hamiltonian \cite{FradkinShenker1979} with Ising matter, where the spin-$1/2$ degrees of freedom $\tau$ on sites are explicitly present together with the $\Zt$ gauge fields $\sigma$:
\begin{equation}
  \hat H_{\rm FS}=-J_s\sum_v\hat\tau^x_v-J_p\sum_p\prod_{\ell\in p}\hat\sigma^x_\ell
  -h_E\sum_\ell\hat\sigma^z_\ell-h_M\sum_{\ell=(v,v')}\hat\tau^z_v\hat\sigma^x_\ell\hat\tau^z_{v'} .
  \label{eq:S-FS}
\end{equation}
The Gauss-law operators
\begin{equation}
  \hat G_v=\hat\tau^x_v\prod_{\ell\ni v}\hat\sigma^z_\ell
\end{equation}
commute with $\hat H_{\rm FS}$ and physical states satisfy $\hat G_v=+1$. We define on each link new operators $\hat Z_\ell=\hat\sigma^z_\ell$ and $\hat X_\ell=\hat\tau^z_v\hat\sigma^x_\ell\hat\tau^z_{v'}$
which still satisfy the Pauli algebra and commute with every $\hat G_v$. The plaquette term is invariant, since all $\hat \tau^z$ operators contributing to it square to one, and on physical states Gauss's law gives
\begin{equation}
  \hat\tau^x_v=\prod_{\ell\ni v}\hat Z_\ell=\hat A_v .
\end{equation}
Inserting these relations into \cref{eq:S-FS} gives \cref{eq:TC_field} of the main text. The matter degrees of freedom no longer appear, and every state of the $2^{N_l}$-dimensional link Hilbert space is physical.

\paragraph{Limiting cases:} At $h_M=0$ all $\hat A_v$ operators commute with $\hat H$. In the sector $\hat A_v=+1$ the model is the pure $3+1$D $\Zt$ gauge theory with Hamiltonian
\begin{equation}
  \hat H_\text{pure}=-J_p\sum_p\hat B_p-h_E\sum_\ell\hat Z_\ell .
\end{equation}
The model is known to be self-dual (on an infinite lattice) under the map
\begin{equation}
  \hat B_p\to\tilde Z_{\tilde\ell},\qquad \hat Z_\ell\to\tilde B_{\tilde p},
\end{equation}
where $\tilde\ell$ is the dual link that pierces plaquette $p$, and $\tilde p$ the dual plaquette that is pierced by link $\ell$. The constraint $\prod_{p\in\partial c}\hat B_p=1$ for each cube $c$ maps onto Gauss's law on the dual lattice, and the constraint $\hat A_v=+1$ onto $\prod_{\tilde p\in\partial\tilde c}\tilde B_{\tilde p}=1$ for each dual cube $\tilde c$. As the Hamiltonian maps onto itself after $J_p$ and $h_E$ are exchanged, if there is a single transition between the deconfined and confined phases it must occur at $h_E=J_p$. This transition is known to be first order \cite{Creutz1979}. At $h_E=0$, conversely, all $\hat B_p$ commute with $\hat H$. In the sector $\hat B_p=+1$ the map
\begin{equation}
  \hat A_v\to\hat\tau^x_v,\qquad \hat X_\ell\to\hat\tau^z_v\hat\tau^z_{v'}
\end{equation}
gives the transverse-field Ising model on the cubic lattice,
\begin{equation}
  \hat H=-h_M\sum_{\langle vv'\rangle}\hat\tau^z_v\hat\tau^z_{v'}-J_s\sum_v\hat\tau^x_v ,
\end{equation}
which has a critical point at $J_s/h_M\approx5.16$. This sets the value for the deconfined--Higgs transition at $h_M/J_s\approx0.19$. The transition is continuous and belongs to the $4$d Ising$^*$ class. It has therefore mean-field  critical exponents with logarithmic corrections, while the $^*$ means that only $\Zt$-even operators are physical.

\paragraph{Phase diagram from the higher-form symmetry perspective:} At generic couplings $h_M, h_E \neq 0$ both electric and magnetic higher-form symmetries are explicitly broken, but can survive as emergent symmetries of the low energy theory. One can classify each phase depending on whether these symmetries are spontaneously broken or not. The deconfined phase is a condensate of electric loops, a particular example of string-net condensate which spontaneously breaks both higher form symmetries. The Higgs phase is a condensate of $e$-particles, in the sense that pairs of $\Zt$ charges proliferate and can be connected by arbitrarily long electric lines. The confined phase, on the other hand, is a condensate of the $m$-loops. Unlike in $2$d, where point-like $m$-particles condense, here we have condensation of extended line-like objects.

\paragraph{Finite temperature phase diagram:} Sudden quenches inject a certain amount of energy into the system; if this is then allowed to evolve to long times and the eigenstate thermalization hypothesis (ETH) holds \cite{Deutsch1991,Srednicki1994,DAlessio2016,Yao2023ETH,LiYao2026ETH}, local observables will approach thermal expectation values corresponding to a canonical ensemble whose temperature $T$ is fixed by the quench energy. While the evolution times that we can access are well below thermalization timescales, it is nonetheless interesting to compare qualitatively the short-to-intermediate expectation values to the thermal equilibrium predictions. In contrast with the two-dimensional case, the magnetic sector stays ordered up to a critical temperature $T_c$. The reason is that magnetic excitations are loop-like and have a cost $ 2 J_p l$ proportional to their length, which prevents them from proliferating at low temperature. The emergent electric one-form symmetry remains spontaneously broken. In the electric sector on the other hand $e$-charges proliferate and the magnetic symmetry is restored. 

\section{Normalization of the excitation densities}
\label{supsec:norm}
To properly compare the excitation production rates at short times, these need to be normalized to account for geometric factors. Each field term acts on a single link. A $\hat Z_l$ term flips the four plaquettes that share link $l$, so the number of fluxes grows as $L_M \simeq 4N_l (ht)^2$, where $N_l=96$ is the number of links and $h\equiv h_E=h_M$, and we define $\tilde{n}_m=L_M /4N_l$. An $\hat X_l$ term instead creates a pair of charges at the two ends of the link. In our geometry, however, the two $\hat z$ links at each vertex connect the same pair of sites. In the sector with $\hat W_z=+1$ their amplitudes add coherently, which doubles the rate on these $N_{\hat z}=32$ links. The number of charges goes therefore as $n_e \simeq 2(N_l+N_{\hat z})(h t)^2$, and we define the normalized density as $\tilde{n}_e=n_e /2(N_l+N_{\hat z})$. The normalized densities $\tilde{n}_e$ and $\tilde{n}_m$ are used in \cref{fig:TC_quench}\textbf{d}.

\section{Effects of the toric code topological sector on quench dynamics}
\label{supsec:sectors}
In the first quantum simulation experiment considered in the main text, we analyze the effects of a quench from the toric code ground state to finite values of $h_E$ and $h_M$. In the thermodynamic limit the behavior of charge and loop observables is not expected to depend on the specific topological sector chosen for the ground state. In a finite geometry however topological order is not strict, as the sectors can mix at order $(h/J)^{L_\text{min}}$ and the initial choice can have a considerable impact. In particular, our $4\times4\times2$ system has a short direction $L_z=2$ along which charge and fluxes can wrap around and return to their initial position after two hopping processes only. Similarly, a pair of $\Zt$ charges can be created on the two sites along $\hat z$ by acting on either of the two links in this direction and hence enhancing their production. Specific choices of initial states can result in destructive interference that enhances or hinders excitation production. The two $\hat z$ links $\ell,\ell'$ joining the same pair of sites form a non-contractible Wilson loop $\hat W_z=\hat X_\ell\hat X_{\ell'}$, so that

\begin{equation}
(\hat X_\ell+\hat X_{\ell'})|\Psi_\text{TC}\rangle=(1+W_z)\,\hat X_\ell|\Psi_\text{TC}\rangle .
\end{equation}

\begin{figure*}[t]
  \centering
  \includegraphics[width=\textwidth]{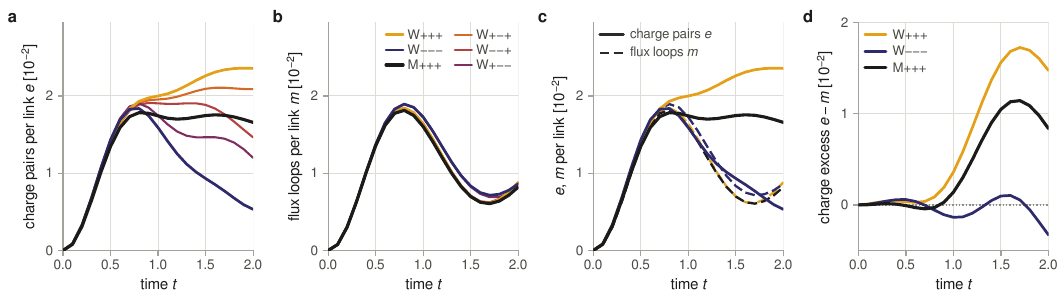}
  \caption{Dependence of $e$ and $m$ dynamics on the topological sector of the pre-quench toric code state, for the $4\times4\times2$ periodic lattice used in the hardware experiment. \textbf{\textsf{a}},\textbf{\textsf{b}},~Normalized density of $e$ and $m$ excitations as a function of the evolution time $t$. The $e$-dynamics is strongly affected, with $W_z=-1$ sectors inhibiting charge production the most. $m$-fluxes are largely insensitive to the initial choice. \textbf{\textsf{c}},~Comparison of $e$ and $m$ dynamics for selected sectors. \textbf{\textsf{d}},~Asymmetry in the normalized excitation production for three representative initial topological sectors. All panels are the result of simulations performed with Clifford-augmented tree tensor networks with bond dimension up to $\chi=256$ and $dt=0.1$.}
  \label{fig:sectors}
\end{figure*}

The two amplitudes for creating the same charge pair cancel for $W_z=-1$ and add for $W_z=+1$, whereas each $\hat Z_\ell$ creates a distinct flux loop. The initial sector, fixed by the eigenvalues of three independent non-contractible Wilson loops (or 't Hooft membranes) labeling eight sectors, therefore mainly affects charge creation. For the quenches in the main text we start from $W_x=W_y=W_z=+1$, where the interference is constructive. The same winding path contributes to the link fractions at linear order in $h$: the contributions of ordinary links cancel in the differences of link averages $\langle\hat X\rangle$ and $\langle\hat Z\rangle$, leaving
\begin{equation}
\bigl(\langle\hat X\rangle-\langle\hat Z\rangle\bigr)_\text{lin}=\frac{2N_{\hat z}}{N_l}\,\frac{h}{\Delta}\,\bigl[1-\cos(t \Delta)\bigr],\qquad \Delta=4J_s=8J_p,
\end{equation}
which peaks at $t=\pi/\Delta$ and nearly vanishes at the final time, where $t\Delta\simeq2\pi$. The enhanced production is accounted for in the normalization of excitations explained in \cref{supsec:norm} and used in the main text. \Cref{fig:sectors} shows a comparative tensor-network analysis of the different sectors, which shows how the charge response depends on the topological sector.

\section{Perturbative treatment and its breakdown}
\label{supsec:perturbation}

In this section we describe how a weak-coupling expansion can be applied to the different quenches, and how it breaks down at the couplings used in the hardware experiments. 

We consider the toric-code quench with $J_s=1$, $J_p=1/2$ and small $h_E=h_M=h$, so that a charge pair and an elementary flux loop cost the same energy $\Delta=4J_s=8J_p$. On an infinite cubic lattice, in continuous time, the terms linear in $h$ cancel in $\langle\hat X\rangle-\langle\hat Z\rangle$, and to cubic order we find
\begin{align}
\langle\hat X\rangle-\langle\hat Z\rangle&=h^3\Bigl[\,9t^2\cos(t \Delta )-\tfrac92\,t\sin(t \Delta)\\ \nonumber
&+\tfrac{13}{8}-\tfrac{29}{8}\cos(t \Delta)+\cos(t\tfrac{\Delta}{2})+\cos(t\tfrac{3\Delta}{2})\Bigr]+O(h^5).
\end{align}
The term growing as $t^2$ appears only in $\langle\hat X\rangle$, coming from charges that, once created, hop at no energy cost. The created pairs spread over a band of energies, and the oscillation of $\langle\hat X\rangle$ at frequency $\Delta$ dephases. Flux loops cannot move without paying energy. They contribute only bounded terms, from extending an elementary loop at cost $4J_p=\Delta/2$, and a shift of their oscillation frequency, which appears together with that of the charges in the $t\sin(\Delta t)$ term. The asymmetry therefore has a bulk origin. Its magnitude grows at late times, while its sign follows the phase of the oscillation, which at the final experimental time $t=1.6\simeq2\pi/\Delta$ is close to a maximum. At the field $h=0.3$ used in the experiment, however, this expansion is not reliable. Carried to fifth order on the $4\times4\times2$ torus used in the experiment, the continuous-time expansion gives a lattice-averaged $\langle\hat X\rangle\approx1.21$ at $t=1.6$, above the physical bound of one. The truncated series therefore cannot describe the experiment quantitatively at this field and time. The cubic result nonetheless identifies the mechanism of the asymmetry.

For the open membrane quench ($J_s=J_p=h_E=1$) we treat the single-link fields exactly and expand in the stabilizer couplings. We follow the area left in the original plane, $A_\parallel=\sum_{\ell\in M}(1-\langle\hat X_\ell\rangle)/2$, which lies between $0$ and $16$. At $h_M=1.5$ and $t=0.9$, second order gives a negative area. A second scheme, which keeps the plaquette energies exact and expands only in $J_s$ and $h_E$, gives estimates that change sign from order to order, whereas TTN on the same open lattice gives about $5.8$. The $h_M=1.5$ membrane quench is therefore also in a non-perturbative regime.

\section{Classical simulability of the toric code quenches}
\label{supsec:classical_sim}

Simulating quantum many-body dynamics is challenging for classical numerical methods and is a promising application of quantum computers before fault tolerance.
Conventional tensor-network methods are limited by entanglement growth, which often requires a bond dimension that increases exponentially with time.
More recent approaches, including belief-propagation and Clifford-augmented methods, can extend the accessible regimes, but both are still limited by the entanglement within the system.
Another useful approach is Pauli propagation, also known as sparse Pauli dynamics (SPD) \cite{Begusic2023}, which evolves observables as sums of Pauli strings.
Its cost is controlled by the number of strings needed for an accurate approximation and is limited by the operator non-stabilizerness.
For generic interacting systems, these methods often provide useful results at short to intermediate times, while reliable simulations at longer times remain difficult.

Here we investigate the classical simulability of quenches from the toric-code ground state on the periodic $4\times4\times2$ lattice used in the experiment.
We consider two tasks: simulating the Trotterized circuits implemented on hardware and simulating continuous-time evolution under the Hamiltonian.
The initial state's large entanglement makes conventional tensor-network simulations demanding even before the quench.
We therefore focus on the Clifford-augmented tensor network methods and the SPD simulations.
The SPD results show heuristic convergence for the observables considered.
Continuous-time evolution is more demanding in our simulations, and we cannot establish convergence at the latest times.

\subsection{Problem setup and Clifford augmentation}

The toric code quenches start from the toric code ground state. The ground state is characterized by extremely large bipartite entanglement: the Schmidt spectrum of bi-partitions is flat and has, for a partition-boundary that touches $N_s$ stars, a degeneracy of $2^{N_s-1}$. 
This creates a substantial obstacle for conventional tensor-network representations in three dimensions, where the boundary is a surface. When mapping a higher-dimensional lattice onto an MPS, the required bond dimension is at least the Schmidt rank across each cut in the chosen ordering.
For a $3$d system of dimensions $L_x\times L_y\times L_z$ with $L_x \geq L_y \geq L_z$ and full periodic boundary conditions, heuristically, the ideal choice for the half-system partition is two cuts in the $yz$-plane giving for different logical sectors the following minimal bond dimension requirements:

\begin{center}
\setlength{\tabcolsep}{12pt}
\begin{tabular}{l c}
\toprule
Fixed logical operators & $\log_2\chi$ \\
\midrule
$\{\hat H_{yz},\hat W_y,\hat W_z\}$ & $2L_yL_z-2$ \\
$\{\hat W_x,\hat W_y,\hat W_z\},\ \{\hat H_{yz},\hat H_{xz},\hat W_z\},\ \{\hat H_{yz},\hat W_y,\hat H_{xy}\}$ & $2L_yL_z-1$ \\
$\{\hat W_x,\hat H_{xz},\hat W_z\},\ \{\hat W_x,\hat W_y,\hat H_{xy}\},\ \{\hat H_{yz},\hat H_{xz},\hat H_{xy}\}$ & $2L_yL_z$ \\
$\{\hat W_x,\hat H_{xz},\hat H_{xy}\}$ & $2L_yL_z+1$ \\
\bottomrule
\end{tabular}
\end{center}

The differences between sectors arise from the logical constraints shared across the partition.
For the periodic $4\times4\times2$ geometry and the sector $\hat W_x=\hat W_y=\hat W_z=+1$ used in the experiment, the half-system partition carries $15$ bits of entanglement.
An exact representation therefore requires $\chi\geq2^{15}$ across this partition already at $t=0$.
This makes conventional MPS and TTN simulations with such a partition impractical at the bond dimensions considered here.

We address this issue by adopting a recently introduced technique where a tensor network ansatz
is augmented by a Clifford circuit that disentangles the initial state
\cite{quian2024aug,bacciconi2026pullingstringsrealtime}.
Since the toric-code ground state is a stabilizer state, it can be written exactly as
\begin{equation}
|\Psi_\text{TC}\rangle  = \mathcal{C}|\uparrow\rangle^{\otimes N},
\end{equation}
where $\mathcal C$ is a Clifford circuit, which completely absorbs the entanglement.
We then write the evolving state as
\begin{equation}
    |\Psi(t)\rangle=\mathcal C|\psi(t)\rangle,
\end{equation}
and represent only $|\psi(t)\rangle$ as a tensor network.
The circuit $\mathcal C$, which we call the Clifford frame, accounts for all the initial entanglement, so that $|\psi(0)\rangle$ is a product state.
We consider similar approaches as in Ref.~\cite{bacciconi2026pullingstringsrealtime} to keep the Clifford frame $\mathcal{C}$ is kept fixed during the time evolution.

Within the given fixed frame, the Hamiltonian and observables are transformed accordingly
\begin{equation}
    \hat H \rightarrow \hat H' = \mathcal{C}^{\dagger}\hat H\mathcal{C}, \qquad \qquad
    \hat O \rightarrow \hat O' = \mathcal{C}^{\dagger}\hat O\mathcal{C},
    \label{eq:H_conj_clif}
\end{equation}
and expectation values are evaluated as
\begin{equation}
    \langle\hat O\rangle
    =\langle\psi(t)|\hat O'|\psi(t)\rangle
\end{equation}
for normalized $|\psi(t)\rangle$.
Clifford conjugation maps each Pauli string to another Pauli string, up to a sign.
The transformed Hamiltonian therefore remains a sum of Pauli strings, although their support can become nonlocal.
The initial-state representation is exact, but entanglement can still grow in $|\psi(t)\rangle$ during the evolution.

We use this construction for both the circuit and continuous-time simulations.
The specific Clifford frame and the method used to evolve the transformed state are described below.

\subsection{Circuit simulation}
\label{app:classical_sim}

We first simulate the Trotterized circuits implemented on hardware, using SPD and Clifford-augmented matrix-product states (CA-MPS).

\subsubsection{Sparse Pauli Dynamics}

The SPD simulation represents time-evolved operators in the Heisenberg picture as sums of Pauli strings,
\begin{equation}
    O(t) = \sum_i c_i(t) P_i
    \approx \sum_{i:\,|c_i(t)|>\delta} c_i(t) P_i.
\end{equation}
Keeping only Pauli strings whose coefficients exceed a truncation threshold $\delta$ controls the simulation complexity.
This is the common ``coefficient-based'' truncation scheme of SPD.
The discarded operator norm provides a diagnostic of truncation. We can monitor the kept norm to monitor the convergence.
We note that the retained operator norm provides a heuristic check but do not by themselves establish rigorous error bounds.
In this SPD simulation, we use a small truncation threshold of $10^{-8}$ and vary the maximum number of retained strings from $10^6$ to $3\times10^8$. A runtime memory of approximately $80$~GB is required with $3\times10^8$ Pauli strings.

\begin{figure}[t]
    \centering
    \includegraphics[width=0.95\linewidth]{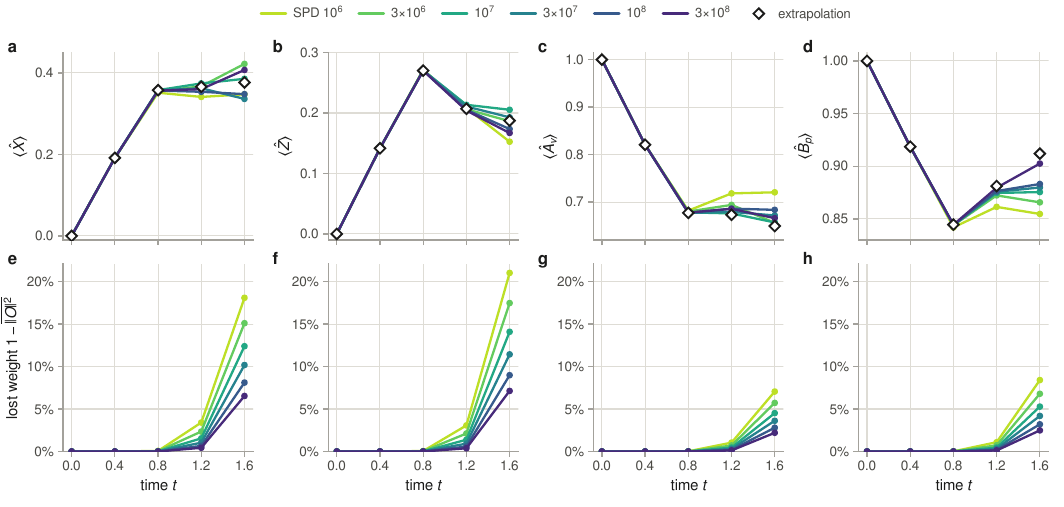}
    \caption{\textbf{SPD convergence for the toric-code quench.}
    Results for the periodic $4\times4\times2$ lattice at
    $J_s=1$, $J_p=0.5$, $h_E=h_M=0.3$, and $\delta t=0.4$.
    Top row: expectation values averaged over four translation
    representatives and the relevant orientations, for string
    caps from $10^6$ to $3\times10^8$ and coefficient cutoff
    $10^{-8}$.
    Open diamonds show heuristic linear extrapolations to
    zero operator weight truncation using all six caps.
    Bottom row: the corresponding averages of the individual
    retained Pauli-coefficient norms squared.
    These weights are truncation diagnostics rather than
    observable error bounds.}
    \label{fig:spd_convergence}
\end{figure}

The SPD results are shown in Fig.~\ref{fig:spd_convergence}.
The partitioned Trotter circuit reduces the translation symmetry of the Hamiltonian.
We therefore average each observable over four translation representatives and, where applicable, the three link or plaquette orientations.
The expectation values depend only weakly on the string cap
through the third Trotter step, $t=1.2$.
Comparing the two largest caps, $10^8$ and $3\times10^8$,
the absolute changes remain below $7\times10^{-3}$ for all
four observable families through this time.

At the final hardware time, $t=1.6$, the expectation values retain a visible dependence on the string cap.
We show linear extrapolations of each observable against its mean discarded weight to zero discarded weight as heuristic estimates.
In principle, we consider even the last point to be still classically simulable as we expect a larger scale SPD simulation on a larger cluster can obtain converged results.

\subsubsection{Clifford-augmented matrix-product state simulation}

The second approach we consider is the Clifford-augmented matrix-product state (CA-MPS) method~\cite{quian2024aug,bacciconi2026pullingstringsrealtime}.
We take the first part of the quantum circuit that prepares the toric code state as the Clifford frame $\mathcal C$.
We simulate the remaining circuit in this fixed Clifford frame using an MPS with open boundary conditions,
writing the state as $|\Psi(t)\rangle=\mathcal{C}|\psi(t)\rangle$,
where $|\psi(t)\rangle$ is represented as an MPS.
The Clifford frame can, in principle, be updated during the evolution.
However, among the adaptive update schemes we tested, keeping the toric code frame fixed gave the best results.

For each Pauli rotation $U=\exp(-i\theta P)$ in the circuit, we have
\begin{equation}
    U\mathcal{C}|\psi\rangle = \mathcal{C}\mathcal{C}^\dagger U\mathcal{C}|\psi\rangle
    = \mathcal{C}\exp(-i\theta\widetilde{P})|\psi\rangle,
    \qquad
    \widetilde{P}=\mathcal{C}^{\dagger}P\mathcal{C}.
\end{equation}
Since $\mathcal{C}$ is Clifford, $\widetilde{P}$ is again a Pauli string, up to a sign.
The transformed rotation therefore has the exact form
\begin{equation}
    \exp(-i\theta\widetilde{P})
    = \cos\theta\,I - i\sin\theta\,\widetilde{P},
\end{equation}
which admits a matrix-product operator (MPO) representation with bond dimension $D_\text{MPO}=2$, even when $\widetilde{P}$ has long-range support.
We thus evolve the MPS by successive MPO applications and compress it using singular-value decomposition (SVD), retaining at most $\chi$ Schmidt coefficients on each bond.
We tested several compression schemes and ultimately used standard SVD truncation. Observables are evaluated in the same frame,
\begin{equation}
    \langle O\rangle
    = \langle\psi(t)|\mathcal{C}^{\dagger}O\mathcal{C}|\psi(t)\rangle,
\end{equation}
for a normalized MPS $|\psi(t)\rangle$. To monitor truncation, we use a fidelity estimate based on the discarded Schmidt weights,
\begin{equation}
    F_{\mathrm{est}}(t)
    \equiv \exp\!\left[-\sum_{j\leq t}\epsilon_j\right]
    \approx \prod_{j\leq t}(1-\epsilon_j),
\end{equation}
where $\epsilon_j$ is the relative discarded squared Schmidt weight at compression $j$, and the sum includes all compressions up to time $t$.
The approximation assumes small individual discarded weights.
This quantity is a heuristic estimate, rather than the exact fidelity with the untruncated state.

\begin{figure}[t]
    \centering
    \includegraphics[width=\linewidth]{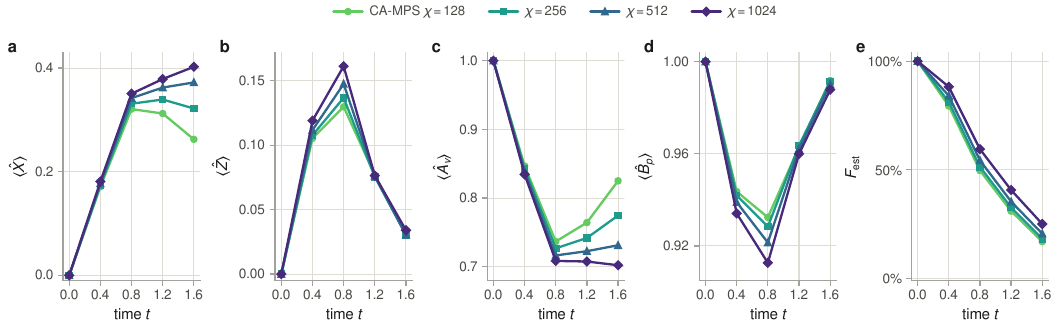}
    \caption{\textbf{CA-MPS convergence for the toric-code quench.}
    Results for the periodic $4\times4\times2$ lattice at
    $J_s=1$, $J_p=0.5$, $h_E=h_M=0.3$, and $\delta t=0.4$,
    using a fixed toric-code Clifford frame and bond dimensions
    $\chi=128$, $256$, $512$, and $1024$.
    \textbf{\textsf{a-d}},~Normalized expectation values averaged over
    all lattice positions and the relevant orientations.
    \textbf{\textsf{e}},~The heuristic fidelity estimate
    $F_{\mathrm{est}}=\exp[-\sum_j\epsilon_j]$,
    where $\epsilon_j$ is the relative discarded Schmidt weight at compression $j$.
    }
    \label{fig:ca_mps_convergence}
\end{figure}

The CA-MPS results are shown separately in
\cref{fig:ca_mps_convergence}, for bond dimensions
$\chi=128$, $256$, $512$, and $1024$.
Although the Clifford frame accounts for the initial entanglement exactly, truncation during the subsequent evolution remains substantial.
At $\chi=1024$, the heuristic fidelity estimate
$F_{\mathrm{est}}$ decreases to approximately $0.59$ after two steps and $0.25$ after four steps.
Based on extrapolation, the required bond dimension to retain reasonable fidelity, e.g., 50\%, is well beyond the reach. As a result, we conclude that CA-MPS cannot simulate this dynamic.

\subsection{Continuous-time simulations}

We next consider the simulation of the continuous time limit of the same dynamics. We consider this simulation to understand how the digital dynamics approaches the continuous-time limit and whether the classical methods converge in that limit.

\subsubsection{Clifford-augmented TDVP}

We simulate continuous-time evolution using Clifford-augmented time-dependent variational principle (CA-TDVP) with tree tensor networks (TTN).
In the fixed Clifford frame introduced above, we evolve the initial product state under the transformed Hamiltonian $\hat H'=\mathcal C^\dagger\hat H\mathcal C$.
As in Ref.~\cite{bacciconi2026pullingstringsrealtime}, the frame is kept fixed throughout the evolution.

The frame is constructed from a spanning tree of the lattice, optimized to reduce the number of TTN bonds crossed by the transformed Pauli strings.
The TTN groups the $96$ physical qubits in a geometric binary tree with $128$ slots, including $32$ idle slots.
Starting from the product state in the frame, the tensors are padded to the chosen bond dimensions with a small random perturbation of scale $10^{-8}$ and normalized.
This initialization supplies the additional bond subspaces, since single-site TDVP cannot increase the bond dimensions during evolution.

The single-site time-dependent variational principle evolves the frame state according to
\begin{equation}
    \frac{\rmd}{\rmd t}|\psi_\chi(t)\rangle
    =-i\,\mathcal P_{T_{\psi_\chi}}\hat H'|\psi_\chi(t)\rangle,
    \label{eq:ca_ttn_tdvp}
\end{equation}
where $\mathcal P_{T_{\psi_\chi}}$ projects onto the tangent space of the TTN manifold at the current state.
We use the single-site \texttt{qtealeaves} implementation~\cite{qtealeaves}, with the \texttt{qredtea}/PyTorch backend in double complex precision, maximum bond dimensions $\chi=128,256$, integration step $\Delta t_{\rm TDVP}=0.1$, and SVD cut ratio $10^{-30}$.
This method targets the continuous Hamiltonian without a Trotter decomposition of $\hat H'$, but it retains both variational projection error and finite integration-step error.

\begin{figure*}[t]
    \centering
    \includegraphics[width=\textwidth]{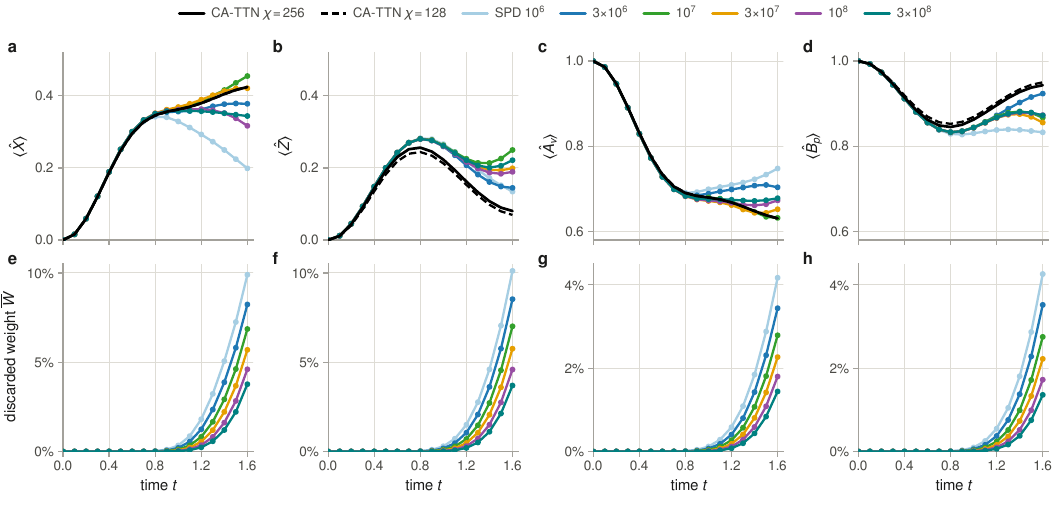}
    \caption{\textbf{Classical simulations of the continuous-time toric-code quench.}
    Periodic $4\times4\times2$ lattice, $W_x=W_y=W_z=+1$, $J_s=1$, $J_p=0.5$, and $h_E=h_M=0.3$.
    \textbf{\textsf{a-d}},~Link and stabilizer observables through $t=1.6$, averaged as specified below.
    Black dashed and solid curves are fixed-frame CA-TTN single-site TDVP results at $\chi=128$ and $256$, respectively, with $\Delta t_{\rm TDVP}=0.1$.
    Colored curves show SPD for the symmetric second-order circuit with $\delta t=0.1$, coefficient cutoff $10^{-10}$, and string caps $10^6$, $3\times10^6$, $10^7$, $3\times10^7$, $10^8$, and $3\times10^8$.
    \textbf{\textsf{e-h}},~Mean discarded squared Pauli-coefficient weight $\overline W$ for each corresponding observable family, defined in \cref{eq:spd_discarded_weight}.
    }
    \label{fig:continuous_time_comparison}
\end{figure*}

\subsubsection{SPD with a reduced Trotter step.}
As an independent comparison, we propagate observables using the symmetric second-order partition-centered circuit of \cref{eq:partition}, with outer block $\hat K_{\mathsf A}$ and step $\delta t=0.1$.
Adjacent outer half-steps are merged, and intermediate Pauli expansions are reused between successive measurement times.
We set the coefficient cutoff to $10^{-10}$ and show completed string-cap runs from $10^6$ to $10^8$, together with the available results at $3\times10^8$.
The completed runs include all four translation representatives and all relevant orientations, giving $12$ representatives each for $\hat X$, $\hat Z$, and $\hat B_p$, and four for $\hat A_v$.
These are finite-step approximations to continuous-time evolution; their errors still include both Pauli truncation and Trotter error.

For each initially normalized Pauli observable, we monitor the discarded squared coefficient weight
\begin{equation}
    W_O(t)=\sum_{g\leq t}\|\delta c_{O,g}\|_2^2
    =1-\sum_P|c_{O,P}(t)|^2,
    \label{eq:spd_discarded_weight}
\end{equation}
where $g$ runs over the truncations along the Heisenberg evolution of that endpoint observable.
We do not renormalize the truncated operators.
The lower panels of \cref{fig:continuous_time_comparison} average $W_O$ within each observable family.
This quantity measures lost coefficient weight and does not provide a rigorous bound on the error in an expectation value.

\paragraph{Comparison and convergence:}
\Cref{fig:continuous_time_comparison} compares the two methods through $t=1.6$.
The two CA-TTN bond dimensions give similar curves, but the SPD estimates differ appreciably from them in several observables.
For example, at $t=1$ the largest completed SPD cap gives $\overline{\langle\hat Z\rangle}=0.2602$, compared with $0.2228$ for CA-TTN at $\chi=256$.
We have ruled out the trotterization effect of SPD simulation by halving the SPD step to $\delta t=0.05$ at the same cap and observe similar value $0.2606$.
Thus, at this time where SPD is still converging, we have indication of CA-TDVP may deviate from the exact values.

An independent CA-TTN implementation evaluates the instantaneous projection residual
\begin{equation}
\epsilon_{\rm proj}(t)=\bigl\|(1-\mathcal P_{T_{\psi_\chi}})\hat H'|\psi_\chi(t)\rangle\bigr\|_2.
\end{equation}
Its time integral is already of order unity by $t\simeq1$ at both tested bond dimensions, $\chi=128,256$.
This TDVP projection error suggests that we cannot consider the CA-TTN result converge despite the small change in doubling the bond dimension.

At $t=1.6$, the completed SPD runs also show substantial, nonmonotonic cap dependence. Similar to the circuit simulation, we expect a larger scale SPD simulation could obtain convergent result.

\paragraph{Conclusion:}

The circuit and continuous-time calculations provide complementary benchmarks for the hardware experiment.
For the circuit simulations, SPD shows heuristic convergence for the observables considered, although the convergence checks do not provide rigorous error bounds.
For the continuous-time simulation, both the CA-TDVP with TTN and the SPD simulations remained unconverged at later time, indicating the continuous time simulation is likely harder than the trotterized dynamics.
Overall, we conclude these quantum dynamic simulations are within but at the limit of conventional classical simulation methods.

\section{Topology and Logical Observables during Quenches}
\label{supsec:topo_dyn}

\begin{figure*}[t]
  \centering
  \includegraphics[width=\textwidth]{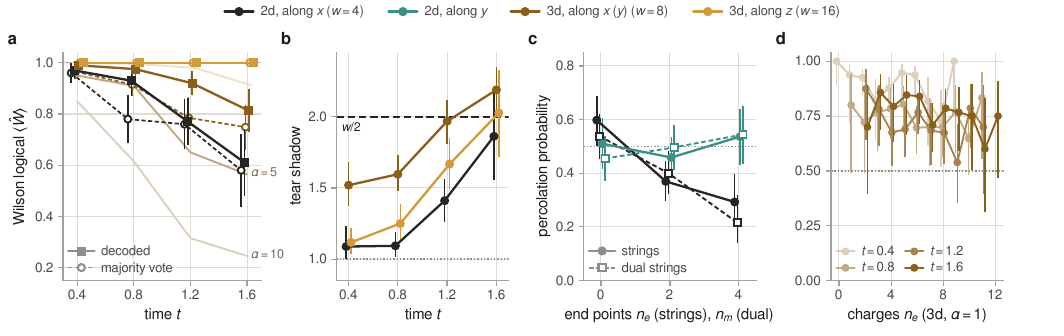}
  \caption{\textbf{Topological diagnostics.}
\textbf{\textsf{a}},~Readout. Wilson logicals, decoded (filled squares, solid lines) and by majority vote (open circles, dashed lines), at $\alpha = 1$; faint lines: $3$d decoded values at the noise amplifications $\alpha = 5$ and $10$.
\textbf{\textsf{b}},~Tear width. The number of transverse positions covered by the tear of a Wilson line that reads $-1$, at $\alpha = 1$, with the minimal tear at $1$ and the $2$d minimal failure weight $w/2 = 2$.
\textbf{\textsf{c}},~Percolation probability in $2$d against the number of string end points in the shot, pooled over the four time steps: electric strings against charges $n_e$ (filled, solid) and dual strings against fluxes $n_m$ (open, dashed). In the $2$d sector ($\hat{W}_x = \hat{H}_y = +1$) the winding parity along $x$ is free for both string types, so about half of the shots carry a forced winding; along $y$ it is fixed to even.
\textbf{\textsf{d}},~Percolation probability in $3$d of electric strings along $x$ and $y$ against $n_e$ at $\alpha = 1$, one curve per time step (lines along $x$ and $y$ in the same shot are counted separately).}
  \label{fig:topo_dyn}
\end{figure*}

The quenches in the main text start from specific logical sectors: $\hat{W}_x = \hat{W}_y = \hat{W}_z = +1$ for $3$d and $\hat{W}_x = \hat{H}_y = +1$ for $2$d. Here we ask how well the logical information survives the quench and the hardware noise, and what removes it. All values are raw hardware data; no zero-noise extrapolation is used in this section.

Figure~\ref{fig:topo_dyn}\textbf{a} compares two readouts of the Wilson logicals: a majority vote over parallel representatives, and minimum-weight decoding~\cite{Dennis2002}. The decoder identifies fluxes in $X$-basis snapshots as syndromes and constructs the smallest set of flipped links that explains them, solved exactly as an integer program~\cite{Landahl2011}; ties between the two logical classes count as $0$. At $\alpha = 1$, decoding raises the $2$d and the $3$d $x$ logical at every time. Every decoded $3$d snapshot at $\alpha = 1$ and $5$ returns $\hat{W}_z = +1$; only at the strongest noise amplification does the $3$d $z$ logical fall ($0.94$), where decoding no longer improves on the majority vote. In contrast, the decoded $2$d logical falls to about $0.6$ by $t = 1.6$. This is consistent with the weight $w$ of the smallest undetectable $Z$ error that flips $\hat{W}$: $w = 4$ in $2$d, and $w = 8$ ($x$) and $w = 16$ ($z$) in $3$d. Minimum-weight decoding corrects every error of weight below $w/2$; from $w/2$ on it can fail. The $2$d and $3$d runs also differ in device, noise pattern, and circuit, so this comparison is qualitative.

Figure~\ref{fig:topo_dyn}\textbf{b} measures the tear of a Wilson line that reads $-1$, as the number of transverse positions it covers. A majority vote over parallel lines is lost once the tear covers half of them, $w/2$. In $2$d and for $3$d $z$ the tear starts close to the minimal tear of a single position and grows to about two positions by the final time $t = 1.6$. In $2$d the tear reaches the minimal failure weight $w/2 = 2$ within errors at $t = 1.6$, when the $2$d logical drops (Fig.~\ref{fig:topo_dyn}\textbf{a}). In $3$d the tears are of similar size but stay far below the minimal failure weights $w/2 = 4$ ($x$) and $8$ ($z$). The conclusion is that noise tears $2$d and $3$d lines alike, and only the $2$d tears reach the size needed to flip the logical. This is consistent with the $3$d logicals being protected by their larger cross-section.

Figure~\ref{fig:topo_dyn}\textbf{c},\textbf{d} shows what removes the winding. We condition the probability that a string network percolates along a given cycle on the number of string end points in the shot: charges $n_e$ for electric strings, fluxes $n_m$ for $2$d dual (magnetic) strings.
In $2$d (Fig.~\ref{fig:topo_dyn}\textbf{c}), the four time steps agree within errors, so we pool them. Along $x$, where the sector leaves the winding parity free and about half of the shots carry a forced winding, the percolation probability drops steadily as end points are added, and electric and dual strings behave alike. Along $y$, where nothing is forced, it stays at about $1/2$ for both. In $3$d (Fig.~\ref{fig:topo_dyn}\textbf{d}), the picture is different: the charge count barely matters. At fixed $n_e$, the percolation probability instead drops after the first time step and also decreases with the noise level. Along $z$ the strings percolate almost always. The conclusion is that, unlike in $2$d, the $3$d loss of winding is not set by the number of charges.

\section{Monte Carlo results for the toric code quenches}
\label{supsec:qmc}

\begin{figure*}[t]
  \centering
  \includegraphics[width=\textwidth]{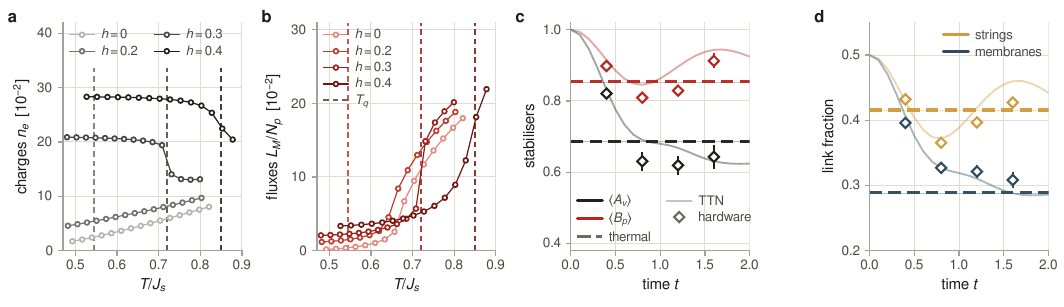}
  \caption{Monte Carlo results for the thermal expectation values of relevant observables, compared with the quench dynamics.
\textbf{\textsf{a}},~Charge density $n_e$ versus temperature for $h=0$ to $0.4$. Dashed lines:
temperature $T_q$ of the thermal state with the energy of the toric-code state.
\textbf{\textsf{b}},~Same for the flux density $L_M/N_p$.
\textbf{\textsf{c}},~Expectation values of the stabilizers after the quench at $h=0.3$ on the $4\times4\times2$
torus. Real time evolution obtained from hardware data and Clifford-augmented TTN at $\chi=256$, compared to the thermal values at the energy of the
toric-code initial state. \textbf{\textsf{d}},~Same for $\hat X$ and $\hat Z$ observables associated with the total membrane area and string length.}
  \label{fig:qmc}
\end{figure*}

To connect the quenches discussed in the main text with the corresponding equilibrium physics, we
compute the finite-temperature properties of the model along the line $h_E=h_M=h$, $J_s=1$,
$J_p=0.5$ using quantum Monte Carlo~\cite{Linsel_2026}.

\Cref{fig:qmc}\textbf{a},\textbf{b} shows the thermodynamic behavior, obtained on periodic $L\times L\times L$ lattices
with $L$ up to 16, through the density of electric charges and magnetic fluxes. At $h=0$, i.e. starting from the toric code ground state, the two species respond differently to temperature, as point-like charges are created at any $T>0$ while flux loops carry a line tension and stay dilute until they proliferate at a certain temperature. At larger $h$ the field dresses the low-temperature state
with many charge pairs. The proliferation of flux loops at finite temperature becomes increasingly abrupt and is accompanied by a depletion of charges. Each quench, fixed by the initial state $|\Psi_\text{in}\rangle$ and by the quench Hamiltonian, injects
a well-defined energy and selects the temperature $T_q$ of the thermal state that the system
will eventually reach. For $|\Psi_\text{in}\rangle$ the toric-code ground state, $T_q$ grows with
$h$, as shown by the dashed lines in \cref{fig:qmc}\textbf{a},\textbf{b}. For small $h$ it lies below the flux-proliferation
temperature, where the equilibrium state has proliferated charges but dilute fluxes. For large $h$
it lies above it, and both species proliferate. Our choice $h=0.3$ sits at the edge of the
first regime.

In \cref{fig:qmc}\textbf{c},\textbf{d} we compare the real-time dynamics of stabilizer and single link observables with the equilibrium values they are expected to attain after thermalization, on the same
$4\times4\times2$ torus used in the hardware runs. The thermal state at $T_q$ is
obtained from Monte Carlo simulations on the same geometry. The star operator $\langle\hat
A_s\rangle$ drops quickly and, within the accessible times, overshoots below its thermal value,
signaling a rapid creation of charges. The plaquette $\langle\hat B_p\rangle$, on the other hand, only
dips briefly towards equilibrium before returning towards its initial value, as minimal flux loops
recombine instead of growing. \Cref{fig:qmc}\textbf{d} shows how $\hat Z$ and $\hat X$ operators, corresponding to string and membrane fractions, approach their thermal values. 

The times reachable on hardware are far from full thermalization, and the
system does not equilibrate yet. The comparison nonetheless supports our choice of parameters: at $h=0.3$ the
energy of the quench goes predominantly into the electric sector, which proliferates rapidly, while
the magnetic sector retains its slow dynamics. A larger $h$ would drive the proliferation of
magnetic fluxes as well, washing out the difference between the two species of excitations.

\section{Effective $2$d Ising model for membrane dynamics}
\label{supsec:eff_ising}
Deep in the Higgs phase ($h_M\rightarrow \infty$), flat membranes experience a very large surface tension that prevents area-increasing deformations. We can therefore restrict the Hamiltonian to operate on the $\hat z$ links only, all the other ones being fixed to their initial values $\hat X =+1$. Plaquettes become two-body operators, and the on-membrane dynamics is captured by the effective Hamiltonian
\begin{equation}
    \hat H_\text{memb} = -J_p \sum_{\langle ij\rangle}  \hat X_i \hat X_j -h_M \sum \hat X_i -h_E \sum \hat Z_i.
\end{equation}
This is a tilted-field Ising model in two spatial dimensions, with the initial membrane corresponding to the ``ferromagnetic'' state which is pushed high in energy by the longitudinal field $h_M$. Given the initial assumption that the surface tension is large, the dynamics is effectively frozen unless certain resonant processes become available. As described by \cref{eq:resonances} of the main text, these occur when
\begin{equation}
h_M=n_p J_p,
\end{equation}
where $n_p$ is the number of neighbors of a given spin. In the language of the Ising model, a spin flip in the initial state provides an energy gain, which is compensated by the cost of the $n_p$ domain walls created in the process. This is reminiscent of ``vacuum decay'' physics, where the membrane corresponds to the false vacuum and the spin flip is a small resonant bubble of true vacuum. We note however that in our regime $h_M \gg h_E$, so that the split between the two ferromagnetic vacua caused by the longitudinal field is very large.

\section{Implementation of the quantum circuit}
\label{supsec:quantum_circuit}

In this section we show how to construct a low-depth quantum circuit that implements the Trotterized time evolution governed by the Hamiltonian \cref{eq:TC_field}. The general strategy is inherited from \cite{Xu2026Glueballs}, which needs to be adapted to a three-dimensional geometry.
We split the Hamiltonian into a stabilizer part and a field part,
\begin{equation}
  \hat H=\hat K+\hat V,\qquad
  \hat K=-J_s\sum_v \hat A_v-J_p\sum_p \hat B_p,\qquad
  \hat V=\hat E+\hat M,
\end{equation}
where the electric and matter fields are
\begin{equation}
  \hat E=-h_E\sum_\ell \hat Z_\ell,\qquad
  \hat M=-h_M\sum_\ell \hat X_\ell ,
\end{equation}
and $\hat A_v=\prod_{\ell\in v}\hat Z_\ell$, $\hat B_p=\prod_{\ell\in\partial p}\hat X_\ell$.
All stabilizers commute and are grouped into sets whose evolution is applied in parallel by an entangle--rotate--disentangle structure: a CNOT layer $\hat C$ maps the many-body stabilizers onto few-body Pauli strings, these are rotated, and $\hat C$ is undone, using $\hat C^\dagger e^{i\theta\hat P}\hat C=e^{i\theta\hat C^\dagger\hat P\hat C}$. In three dimensions, stars have six legs and every link belongs to four plaquettes, which changes the grouping as described below. The resulting partition $\hat K=\hat K_{\mathsf A}+\hat K_{\mathsf B}+\hat K_{\mathsf R_0}+\hat K_{\mathsf R_1}$ enters the Trotter step discussed in the next section.

\begin{figure*}[t]
  \centering
  \includegraphics[width=\textwidth]{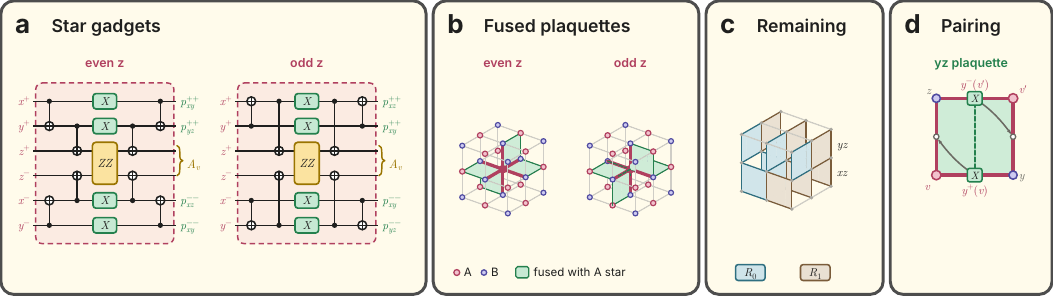}
  \caption{\textbf{Circuit building blocks in three dimensions.}
  \textbf{\textsf{a}},~CNOT templates for $\mathsf A$ stars at even and odd $z$. The star becomes a $ZZ$ rotation on the $z^\pm$ legs. Each $X$ box is half of an $XX$ gate with the $\mathsf A$ star at the opposite corner of the indicated plaquette.
  \textbf{\textsf{b}},~Plaquettes fused with one $\mathsf A$ star (dark center) at even and odd $z$.
  \textbf{\textsf{c}},~Remaining plaquettes, split into the link-disjoint batches $\mathsf R_0$ and $\mathsf R_1$, each implemented by CNOT--$XX$--CNOT at depth 3.
  \textbf{\textsf{d}},~A $yz$ plaquette shared by an $\mathsf A$ star at even $z$ ($v$) and one at odd $z$ ($v'$). The $XX$ gate (dashed) acts on $y^+(v)$ and $y^-(v')$, and the CNOT of each template (grey) copies it onto the $z$ leg of the same star.}
  \label{fig:circuitS}
\end{figure*}

\paragraph{Star layers.} Vertices are colored $\mathsf A$ or $\mathsf B$ by the parity of $v_x+v_y+v_z$. The stars of one color share no links, so each can be given its own CNOT sequence. A six-body star needs a depth-two sequence, which collects $\hat A_v$ onto its two $z$ legs, $\hat C^\dagger\hat Z_{z^+}\hat Z_{z^-}\hat C=\hat A_v$. We use two different constructions, depending on the parity of $v_z$ as shown in \cref{fig:circuitS}\textbf{a}:
\begin{align}
  v_z\ \text{even:}\quad & \{x^+\!\to y^+,\;y^-\!\to x^-\}\ \text{then}\ \{y^+\!\to z^+,\;x^-\!\to z^-\},\nonumber\\
  v_z\ \text{odd:}\quad  & \{y^+\!\to x^+,\;x^-\!\to y^-\}\ \text{then}\ \{x^+\!\to z^+,\;y^-\!\to z^-\},
  \label{eq:S-templates}
\end{align}
where $x^+$ denotes the link $(v,v+\hat x)$ and similarly for the other legs.

\paragraph{Fused plaquettes.} The four in-plane legs of each star carry no $Z$ rotation. In the frame, a single $\hat X$ on one of them maps to two legs of the same star, i.e.\ to the corner of a plaquette at $v$:
\begin{center}
\renewcommand{\arraystretch}{1.1}
\begin{tabular}{c|cccc}
 & $x^+$ & $y^+$ & $x^-$ & $y^-$\\\hline
 $v_z$ even & $x^+y^+$ & $y^+z^+$ & $x^-z^-$ & $x^-y^-$\\
 $v_z$ odd  & $x^+z^+$ & $x^+y^+$ & $x^-y^-$ & $y^-z^-$
\end{tabular}
\end{center}
The two same-color corners of a plaquette are diagonally opposite. Whenever both appear in this table, an $XX$ rotation between the two stars implements the full $\hat B_p$ [\cref{fig:circuitS}(\textbf{d})]. This is the case for every $xy$ plaquette, for $yz$ plaquettes whose lowest corner has even $z$, and for $xz$ plaquettes whose lowest corner has odd $z$, which is why the templates alternate along $z$ [\cref{fig:circuitS}\textbf{b}]. Each color fuses $N$ plaquettes, and its middle layer of $N/2$ $ZZ$ and $N$ $XX$ rotations uses every one of the $3N$ qubits exactly once. The two star layers $\hat K_{\mathsf A}$, $\hat K_{\mathsf B}$ each have two-qubit depth $2+1+2=5$ and together cover all stars and $2N$ of the $3N$ plaquettes. The leftover $xz$ plaquettes at even $z$ and $yz$ plaquettes at odd $z$ are split by the parity of $w_x$ (for $xz$) or $w_y$ (for $yz$), where $w$ is the lowest corner. This gives two link-disjoint batches $\mathsf R_0$, $\mathsf R_1$ [\cref{fig:circuitS}\textbf{c}]. Each plaquette is implemented with the CNOT--$XX$--CNOT gadget of Fig.~\ref{fig:fig1}\textbf{h}, so each batch has depth 3. On a periodic lattice with $N$ vertices, $\hat U_K$ costs $16N$ two-qubit gates (16/3 per qubit) at depth $5+5+3+3=16$, independent of system size: 256 gates for $4\times2\times2$ and 512 for $4\times4\times2$. The construction requires even periodic lengths. At open boundaries, the CNOTs on absent legs are dropped and boundary stars map onto one- or two-body $Z$ rotations.  

\paragraph{Hardware compilation, native gate synthesis, and $2$d comparison circuits.}
Building on the four-partition stabilizer decomposition $\hat{K} = \hat{K}_{\mathsf{A}} + \hat{K}_{\mathsf{B}} + \hat{K}_{\mathsf{R}_0} + \hat{K}_{\mathsf{R}_1}$ above, all $3+1$D quench circuits on the $96$-link periodic $4\times 4\times 2$ torus ($N = 32$ vertices, $512$ two-qubit gates and logical two-qubit depth~$16$ per full $\hat{U}_K$ block) are compiled for Quantinuum Helios-1's all-to-all QCCD architecture into the native gate set $\{\mathrm{PhasedX},\, R_z,\, R_{ZZ}(\theta)\}$, where $R_{ZZ}(\theta) = \exp(-i\frac{\theta}{2}\hat{Z}\otimes\hat{Z})$ is an arbitrary-angle entangler and $R_z$ rotations are tracked virtually in software~\cite{Ransford2026Helios}. Starting from the $96$-qubit toric-code ground-state encoder ($65$ Hadamards and $163$ \textsc{cnot}s in two-qubit depth~$8$), the non-commuting local field block $\hat{U}_V(\tau) = e^{-i\tau\hat{V}} = \prod_\ell \exp[+i\tau(h_E\hat{Z}_\ell + h_M\hat{X}_\ell)]$ is synthesized as a single tilted arbitrary single-qubit rotation per link. For symmetric second-order evolution over $n$ Trotter steps, factoring each step as $\hat{U}_Q(\Delta t) = \hat{Q}_{1/2}\hat{V}_{1/2}\hat{R}_1\hat{V}_{1/2}\hat{Q}_{1/2}$ ($\hat{R} = \hat{K} - \hat{Q}$, with $\hat{G}_a \equiv e^{-ia\Delta t\hat{G}}$) merges every interior boundary pair identically ($\hat{Q}_{1/2}\hat{Q}_{1/2} = \hat{Q}_1$), yielding total evolution two-qubit depth $16n + 3$ ($512n + 80$ gates) for outer partition $\hat{Q} \in \{\hat{K}_{\mathsf{R}_0}, \hat{K}_{\mathsf{R}_1}\}$ or $16n + 5$ ($512n + 176$ gates) for $\hat{Q} \in \{\hat{K}_{\mathsf{A}}, \hat{K}_{\mathsf{B}}\}$. During native rebasing, every \textsc{cnot} in the encoder and stabilizer conjugation layers is decomposed (up to global phase) into a single maximal-angle $R_{ZZ}(\pi/2)$ gate via
$\mathrm{CX}_{c\to t} = [R_z(-\frac{\pi}{2})_c \otimes R_y(\frac{\pi}{2})_t R_z(-\frac{\pi}{2})_t]\,R_{ZZ}(\frac{\pi}{2})_{c,t}\,[I_c \otimes R_y(-\frac{\pi}{2})_t]$,
while the central plaquette $R_{XX}(\theta)$ gates map directly to arbitrary-angle $R_{ZZ}(\theta)$ rotations conjugated by $R_y(\pm\frac{\pi}{2})$ (preserving reduced small-angle gate infidelity at $\theta_{s,p} = -2J_{s,p}\Delta t$, halved in outer $\hat{Q}_{1/2}$ blocks), and adjacent single-qubit gates between entangling layers are fused into one physical $\mathrm{PhasedX}$ pulse plus a virtual $R_z$ update. 

For the companion $2+1$D comparison benchmark at matched fields ($h_E = h_M = 0.3$, $\Delta t = 0.4$, $n = 0,\dots,4$) on the $56$-qubit Quantinuum \texttt{H2-2} processor ($48$ periodic $6\times 4$ link qubits plus $8$ recycled terminal leakage-detection ancillas), we use the analogous partition-merged second-order schedule (outer partition $\mathsf{A}$, $144n + 72$ data $R_{ZZ}$ gates in depth $6n + 3$ following a $74$-gate, depth-$8$ self-dual toric-code encoder). To minimize $X$/$Z$ noise-channel asymmetry on H2-2 without adding entangling gates, each circuit incorporates deterministic period-$3$ $\mathrm{XXYY}$ dynamical decoupling (propagated through intervening gates via Pauli-frame tracking) alongside compiler idle decoupling ($30\,\mathrm{ms}$ threshold).

\section{Trotter error analysis and optimization}
\label{supsec:trotter_analysis}

\subsection{Partitioning schemes}
For any block $\hat G$ we write $\hat U_G(\tau)=e^{-i\tau\hat G}$. A circuit of $N$ steps of length $\delta$ approximates $e^{-iT\hat H}$, with $T=N\delta$, by $[\hat U(\delta)]^N$. We compare three single-step product formulas:
\begin{align}
  \hat U_1(\delta) &= \hat U_E(\delta)\,\hat U_M(\delta)\,\hat U_K(\delta), \label{eq:first}\\
  \hat U_F(\delta) &= \hat U_E(\tfrac\delta2)\,\hat U_M(\tfrac\delta2)\,\hat U_K(\delta)\,\hat U_M(\tfrac\delta2)\,\hat U_E(\tfrac\delta2), \label{eq:field}\\
  \hat U_P(\delta) &= \hat U_{\rm out}(\tfrac\delta2)\,\hat U_V(\tfrac\delta2)\,\hat U_{\rm in}(\delta)\,\hat U_V(\tfrac\delta2)\,\hat U_{\rm out}(\tfrac\delta2). \label{eq:partition}
\end{align}
\Cref{eq:first} is the first-order Lie--Trotter formula.
\Cref{eq:field} is the \emph{field-centered} scheme: the field layers are split in half and placed symmetrically around the stabilizer layers.
\Cref{eq:partition} is the \emph{partition-centered} scheme. Here the stabilizers are split into an outer block and an inner block, $\hat K=\hat K_{\rm out}+\hat K_{\rm in}$. The outer block is split in half, and the field layers are sandwiched between its halves and the inner block. Unless stated otherwise, the outer block is $\hat K_{\rm out}=\hat K_{\mathsf A}$. As all stabilizers commute, the ordering of terms inside $\hat K_{\rm out}$ and $\hat K_{\rm in}$ introduces no error. $\hat V$ is a sum of single-qubit terms on distinct links, so
\begin{equation}
  \hat U_V(\tau)=\prod_\ell \exp\!\bigl[i\tau\,(h_E\hat Z_\ell+h_M\hat X_\ell)\bigr]
\end{equation}
is a layer of single-qubit rotations with no Trotter error. Splitting $\hat E$ from $\hat M$ in \cref{eq:field} is therefore unnecessary. The variant $\hat U_V(\tfrac\delta2)\hat U_K(\delta)\hat U_V(\tfrac\delta2)$, which is \cref{eq:partition} with an empty outer block, is the natural field-centered baseline. At linear order in the fields the two field-centered variants coincide. Adjacent outer half-steps merge:
\begin{equation}
  [\hat U_P(\delta)]^N=\hat U_{\rm out}(\tfrac\delta2)\,
  \bigl[\hat S\,\hat U_{\rm out}(\delta)\bigr]^{N-1}\hat S\,
  \hat U_{\rm out}(\tfrac\delta2),
  \qquad
  \hat S=\hat U_V(\tfrac\delta2)\,\hat U_{\rm in}(\delta)\,\hat U_V(\tfrac\delta2).
\end{equation}
Each step therefore contains the same stabilizer layers as the field-centered scheme. The only overhead is the two unpaired outer half-layers. 

The first half-layer acts on the initial state. For the toric code ground state, which is a stabilizer eigenstate, it only contributes a global phase and can be dropped. In the last half-layer, the stabilizers that are diagonal in the measurement basis can be dropped: stars for $\hat Z$-basis snapshots, plaquettes for $\hat X$-basis snapshots.
The overhead is thus at most one outer layer per circuit, independent of $N$.

\subsection{Leading-order errors}
\label{sec:S-errors}
Applying the Baker--Campbell--Hausdorff (BCH) formula twice gives
\begin{equation}
  \log\hat U_1(\delta)=-i\delta\hat H-\frac{\delta^2}{2}\,\hat C+O(\delta^3),
  \qquad
  \hat C=[\hat E,\hat M]+[\hat E,\hat K]+[\hat M,\hat K]
  \label{eq:lie-bch}
\end{equation}
or, equivalently, $\hat U_1(\delta)=e^{-i\delta\hat H_{\rm eff}}$ with $\hat H_{\rm eff}=\hat H-\tfrac{i\delta}{2}\hat C+O(\delta^2)$. $C$ is defined as the Pauli strings given by the leading-order commutator corrections. The commutators follow from anticommutation of each Pauli operator with the stabilizers it touches, together with $\hat Y\hat Z=i\hat X$ and $\hat Y\hat X=-i\hat Z$:
\begin{equation}
  \hat H_{\rm eff}=\hat H
  +\delta\,h_Eh_M\sum_\ell \hat Y_\ell
  -i\delta\,J_sh_M\sum_\ell \hat X_\ell\bigl(\hat A_{v_\ell}+\hat A_{v'_\ell}\bigr)
  -i\delta\,J_ph_E\sum_\ell \hat Z_\ell\!\sum_{p\ni\ell}\hat B_p
  +O(\delta^2),
  \label{eq:u1decomp}
\end{equation}
where $v_\ell,v'_\ell$ are the two endpoints of link $\ell$. The two stabilizer-dependent terms have a transparent meaning. Acting on a state in which the endpoint stars of $\ell$ have eigenvalues $a,a'$, the matter field becomes
\begin{equation}
  -h_M\hat X_\ell\bigl[1+i\delta J_s(a+a')\bigr]\simeq -h_M\hat X_\ell\,e^{i\delta J_s(a+a')}.
\end{equation}
This gives a phase $e^{\pm i\Delta\delta/2}$ for pair creation and annihilation respectively, while hoppings get no corrections. The electric term behaves the same way: $\sum_{p\ni\ell}\hat B_p=4-2n_\ell$, where $n_\ell$ is the number of frustrated plaquettes around $\ell$. Creating a minimal flux loop acquires the phase $e^{i\Delta\delta/2}$, while loop deformations are untouched. The remaining term adds a spurious transverse field $\delta h_Eh_M\hat Y_\ell$.

\subsection{Higher order errors}
Both symmetric schemes are time-reversal symmetric. Their errors therefore start at third order and contain only odd powers of $\delta$:
\begin{equation}
  \log\hat U(\delta)=-i\delta\hat H-i\delta^3\hat L+O(\delta^5).
\end{equation}
The leading correction of a symmetric product $\hat U_{O_1}(\tfrac\delta2)\hat U_{O_2}(\delta)\hat U_{O_1}(\tfrac\delta2)$ is
\begin{equation}
  \mathcal D(\hat O_1,\hat O_2)=\frac1{24}\bigl[\hat O_1,[\hat O_1,\hat O_2]\bigr]+\frac1{12}\bigl[\hat O_2,[\hat O_1,\hat O_2]\bigr].
  \label{eq:D}
\end{equation}
Applying \cref{eq:D} to the nested products \cref{eq:field} and \cref{eq:partition} gives
\begin{align}
  \hat L_F&=\mathcal D(\hat M,\hat K)+\mathcal D(\hat E,\hat M+\hat K),\\
  \hat L_P&=\mathcal D(\hat V,\hat K_{\rm in})+\mathcal D(\hat K_{\rm out},\hat V+\hat K_{\rm in}).
\end{align}

For $h_M=0$ every star commutes with $\hat H$ and factors out of both product formulas, so the error does not depend on $J_s$. For example,
\begin{equation}
  \hat L_F\big|_{h_M=0}=-\frac1{12}\bigl[\hat K_p,[\hat K_p,\hat E]\bigr]-\frac1{24}\bigl[\hat E,[\hat K_p,\hat E]\bigr],
  \qquad \hat K_p=-J_p\sum_p\hat B_p .
\end{equation}

The cubic generator $\hat L$ contains terms of order $J^2h$, $Jh^2$, and $h^3$, and neither scheme is superior for all parameters. When the stabilizer couplings dominate, the terms linear in the fields ($J^2h$) are the largest and can be understood through a quadrature picture. Consider two eigenstates $|i\rangle,|f\rangle$ of $\hat K$ with energy difference $\Delta$, connected by $\hat V$. To first order in $\hat V$, the exact one-step amplitude in the interaction picture with respect to $\hat K$ is
\begin{equation}
  \langle f|\hat U_I(\delta)|i\rangle
  =-i\langle f|\hat V|i\rangle\int_0^\delta e^{i\Delta t}\,dt
  =-i\delta\,e^{ix}\,\langle f|\hat V|i\rangle\;\mathcal R(x),
  \qquad x=\frac{\Delta\delta}{2},
  \label{eq:exact-int}
\end{equation}
with
\begin{equation}
  \mathcal R(x)=\frac12\int_{-1}^{1}e^{isx}\,ds=\frac{\sin x}{x}=1-\frac{x^2}{6}+O(x^4),
\end{equation}
where $s=2t/\delta-1$.

The exact evolution averages the phase $e^{isx}$ uniformly over the step, whereas a product formula replaces this integral by a discrete sum over the times at which the field layers act, i.e., a quadrature rule. For the partition-centered scheme, let $\Delta_{\rm out}$ be the part of $\Delta$ carried by the outer block, and let $y=\Delta_{\rm out}\delta/2$. Then
\begin{equation}
  \mathcal R_1(x)=e^{ix},\qquad
  \mathcal R_F(x)=\cos x,\qquad
  \mathcal R_P(x)=\cos(x-y).
  \label{eq:quad-Q}
\end{equation}
In the first-order Lie--Trotter formula, the field acts once at the end of the step ($s=+1$), producing an $O(x)$ phase error consistent with \cref{eq:u1decomp}. In the field-centered scheme, two half-weight field layers act at the endpoints $s=\pm1$, realizing the trapezoidal rule: symmetry cancels the $O(x)$ error, leaving a negative remainder
\begin{equation}
  \cos x-\frac{\sin x}{x}=-\frac{x^2}{3}+O(x^4),
\end{equation}
so the endpoints over-weight destructive interference and underestimate the transition amplitude. In the partition-centered scheme, the outer half-layers advance the phase by $y$ before the first field layer and after the second, shifting both quadrature nodes inward. Whenever the outer block carries a fixed fraction $r=\Delta_{\rm out}/\Delta$ of the gap—as occurs when creating or annihilating an elementary excitation—we have $y=rx$, the nodes sit at $s=\pm(1-r)$, and
\begin{equation}
  \mathcal R_P(x)=\cos\bigl[(1-r)x\bigr]=1-\frac{(1-r)^2}{2}\,x^2+O(x^4).
\end{equation}

\begin{figure}
  \centering
  \includegraphics[width=0.7\linewidth]{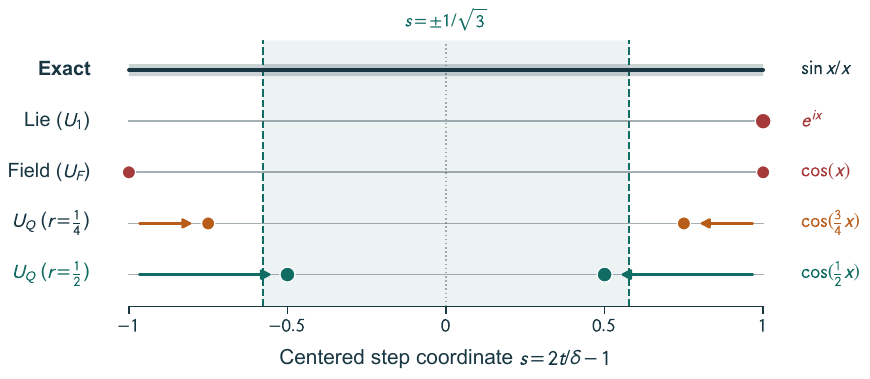}
  \caption{Sampling locations of the field insertions across one step $t \in [0, \delta]$ in the centered coordinate $s \in [-1, 1]$ (with $s = -1, 0, +1$ corresponding to $t = 0, \delta/2, \delta$), alongside the resulting excitation response of a single trotter step (right).
Continuous evolution averages uniformly across the step, whereas first-order Lie--Trotter evolution ($U_1$) concentrates the full weight at the right endpoint ($s = +1$, leaving a leading linear phase error) and field centering ($U_F$) splits the weight equally between the two endpoints ($s = \pm 1$, trapezoidal rule).
Partitioning a fraction $r = \Delta_Q/\Delta$ of the excitation gap into the outer stabilizer half-blocks ($U_Q$) shifts the two equal-weight insertions inward (arrows), placing $r = \frac{1}{4}$ and $r = \frac{1}{2}$ near the optimal nodes $s = \pm 1/\sqrt{3}$ (zeros of \cref{eq:r}; vertical dashed lines) where the leading second-order linear-in-field error vanishes.}
  \label{fig:S1}
\end{figure}

As summarized in \cref{fig:S1}, the ratio of the leading errors of the two symmetric schemes is
\begin{equation}
  \eta(r)\equiv\frac{\langle f|\hat L_P^{\rm lin}|i\rangle}{\langle f|\hat L_F^{\rm lin}|i\rangle}
  =\frac{\tfrac16-\tfrac12(1-r)^2}{-\tfrac13}
  =1-\frac32\,r(2-r),
  \label{eq:r}
\end{equation}
where $\hat L^{\rm lin}$ denotes the part of $\hat L$ linear in the fields. Note the distinction in exactness: the expressions in \cref{eq:quad-Q} hold for all $\delta$ at linear order in $\hat V$, whereas $\eta$ compares only their leading $O(x^2)$ deviations. Three points stand out: at $r=0$ one recovers $\eta(0)=1$ and the two schemes coincide; the optimal placement is given by the zero of \cref{eq:r} at the two-point Gauss--Legendre point $r=1-1/\sqrt3$, where $\eta$ vanishes; and at $r=\tfrac12$ one obtains $\eta(\tfrac12)=-\tfrac18$, yielding an error eight times smaller and of opposite sign.

\subsection{Choice of the outer block}
\label{sec:S-outer}

\begin{figure}
  \centering
  \includegraphics[width=0.99\linewidth]{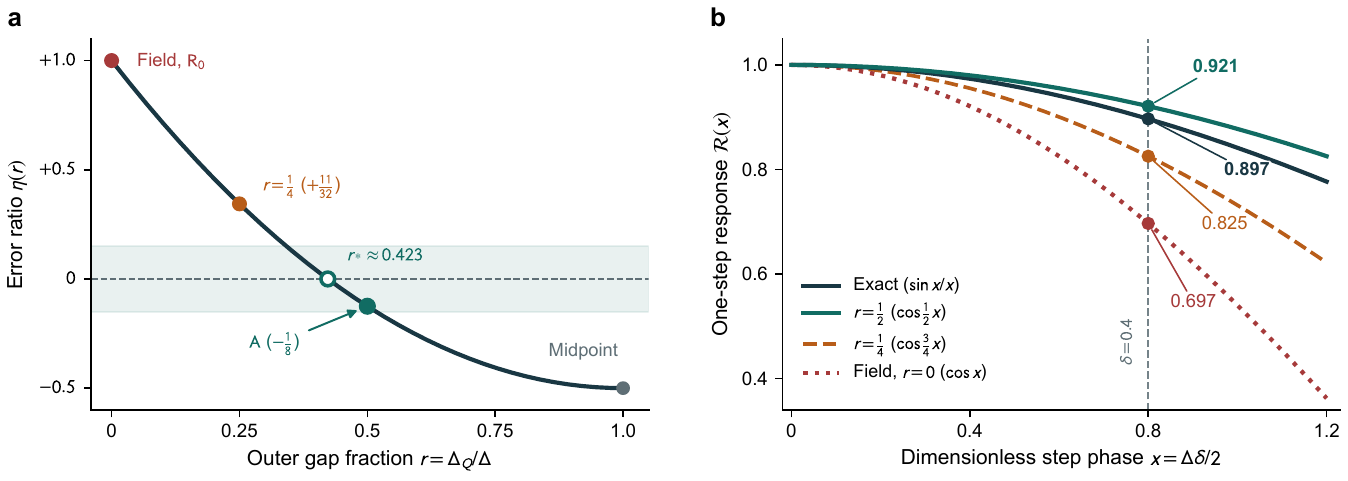}
  \caption{\textbf{Outer block $\mathsf{A}$ versus field centering and $\mathsf{R}_0$.}
\textbf{\textsf{a}},~Leading linear-in-field error ratio $\eta(r)$ versus outer gap fraction $r = \Delta_Q/\Delta$ (see text), normalized to the field-centered trapezoidal limit at $r = 0$ (shared by all $96$ charge links and $32$ unshifted flux links under outer $\mathsf{R}_0$).
The error ratio crosses zero at the optimal nodes $r_* \approx 0.423$ (open circle) and approaches the midpoint-rule limit ($-\frac{1}{2}$) at $r = 1$.
On the $4\times 4\times 2$ torus, outer partition $\mathsf{A}$ places all $96$ charge links and $32$ flux links at $r = \frac{1}{2}$ ($\eta = -\frac{1}{8}$) and the remaining $64$ flux links at $r = \frac{1}{4}$ ($\eta = +\frac{11}{32}$, also realized by $64$ flux links under $\mathsf{R}_0$); the shaded band marks $|\eta| \le 0.15$.
\textbf{\textsf{b}},~Finite-step excitation response $\mathcal{R}(x)$ versus dimensionless step phase $x = \Delta\delta/2$.
At the Helios-1 step $\delta = 0.4$ ($x = 0.8$ for $\Delta = 4$, vertical dashed line), field centering ($0.697$) substantially underestimates the exact response ($0.897$), whereas $r = \frac{1}{4}$ ($0.825$) reduces the deviation and $r = \frac{1}{2}$ ($0.921$) closely tracks the exact curve.}
  \label{fig:S2}
\end{figure}

We use $J_s=1$ and $J_p=\tfrac12$, so both elementary excitations share the same gap $\Delta=4$: applying $\hat X_\ell$ creates a charge pair (two stars, gap $4J_s$), whereas applying $\hat Z_\ell$ creates a minimal flux loop (four plaquettes, gap $8J_p$). The gap fraction $r$ depends on how many of the flipped stabilizers belong to the outer block (\cref{tab:S1,fig:S2}). Partition $\mathsf A$ contains exactly one of the two stars touching every link, placing every charge pair at $r=\tfrac12$; for flux loops, two-thirds of the links have one of their four plaquettes in $\mathsf A$ ($r=\tfrac14$) and the remaining third have two ($r=\tfrac12$). By contrast, partition $\mathsf R_0$ contains no stars, so it reduces to the field-centered scheme for charge pairs while leaving one-third of the flux-loop links unshifted at $r=0$.

\begin{table}
\centering
\small
\renewcommand{\arraystretch}{1.12}
\begin{tabular}{@{}llllc@{}}
\toprule
Excitation ($\Delta=4$) & Outer block & Links: $r=\Delta_{\rm out}/\Delta$ & $\eta(r)$ & $\mathcal R_P$ at $\delta=0.4$\\
\midrule
$\hat X_\ell$: charge pair & $\mathsf A$   & 96: $r=\tfrac12$ & $\mathbf{-1/8}$ & $\mathbf{0.921}$\\
(two stars, $4J_s$)        & $\mathsf R_0$ & 96: $r=0$ & $1$ & $0.697$\\[2pt]
$\hat Z_\ell$: flux loop   & $\mathsf A$   & 64: $r=\tfrac14$;\; 32: $r=\tfrac12$ & $\tfrac{11}{32}$;\; $-\tfrac18$ & $0.825$;\; $0.921$\\
(four plaquettes, $8J_p$)  & $\mathsf R_0$ & 64: $r=\tfrac14$;\; 32: $r=0$ & $\tfrac{11}{32}$;\; $1$ & $0.825$;\; $0.697$\\
\bottomrule
\end{tabular}
\caption{Gap fraction $r$ carried by the outer block, error ratio $\eta(r)$, and response $\mathcal R_P=\cos[(1-r)x]$ at $\delta=0.4$ ($x=0.8$) on the $96$-link torus. For reference, the exact value is $\mathcal R(0.8)=0.897$ and the field-centered scheme gives $\cos 0.8=0.697$. For resonant processes (\cref{sec:S-resonant}), partition $\mathsf A$ suppresses charge hopping by $\cos(J_s\delta)=0.980$, $0.955$, and $0.921$ at $\delta=0.2$, $0.3$, and $0.4$, respectively, and suppresses a flux-loop corner move by $\cos(J_p\delta)=0.980$ at $\delta=0.4$.}
\label{tab:S1}
\end{table}

Two considerations go beyond the linear analysis. First, in the proximity of $h_M=0$ the star sector is almost inert and the flux-loop channel in \cref{tab:S1} dominates. Partition $\mathsf A$ then gains only a modest advantage over $\mathsf R_0$ by removing the unshifted ($r=0$) links; once $h_M>0$, the charge-pair channel turns on and the $r=\tfrac12$ placement of $\mathsf A$ opens a substantial gap over both the field-centered scheme and $\mathsf R_0$. Second, \cref{eq:r} captures only the $J^2h$ part of $\hat L$. At finite fields $h\sim0.3$--$0.5$, multi-excitation ($Jh^2$) and pure-field ($h^3$) terms also contribute, which is why the full operator-norm gain of $\mathsf A$ at $(h_E,h_M)=(0.3,0.3)$ (\cref{sec:S-norm}) is more moderate than the factor of eight suggested by $\eta(\tfrac12)$ alone.

\subsection{Numerical norm of Trotter error}
\label{sec:S-norm}

We define the trace-orthogonality norm in the Pauli basis as
\begin{equation}
  C(D) = \left[2^{-N}\operatorname{Tr}(D^\dagger D)\right]^{1/2}
       = \left(\sum_P |c_P|^2\right)^{1/2},
  \label{eq:norm}
\end{equation}
where $N$ is the total number of qubits and $D=\sum_P c_P P$. In this section we evaluate \cref{eq:norm} on the $4\times4\times2$ periodic lattice ($N=96$). Taking $D=-\tfrac{i}{2}\hat C$ at first order ($C_1$) and $D=\hat L_F, \hat L_P$ at second order ($C_F$, $C_{\mathsf A}$, $C_{\mathsf R_0}$), we compare $\delta^2 C_1$ against $\delta^3 C_{F,\mathsf A,\mathsf R_0}$ in \cref{tab:S2}.

\begin{table}
\centering
\renewcommand{\arraystretch}{1.14}
\begin{tabular}{@{}llrrrrrr@{}}
\toprule
$h_E$ & $h_M$ & $C_1$ & $C_F$ & \textbf{$C_{\mathsf A}$} & $C_{\mathsf R_0}$ & $\mathsf A$ vs.\ field & $\mathsf A$ vs.\ $\mathsf R_0$\\
\midrule
$0.30$&$0$     &2.9394&1.6174&\textbf{1.2174}&1.4050& $-24.7\%$ & $-13.4\%$\\
$0.30$&$0.025$ &2.9606&1.6349&\textbf{1.2213}&1.4240& $-25.3\%$ & $-14.2\%$\\
$0.30$&$0.05$  &3.0235&1.6865&\textbf{1.2332}&1.4799& $-26.9\%$ & $-16.7\%$\\
$0.30$&$0.10$  &3.2629&1.8804&\textbf{1.2859}&1.6865& $-31.6\%$ & $-23.8\%$\\
\midrule
$0.10$&$0.10$  &1.6999&1.0666&\textbf{0.5278}&1.0248& $-50.5\%$ & $-48.5\%$\\
$0.20$&$0.20$  &3.4167&2.1823&\textbf{1.2069}&2.0886& $-44.7\%$ & $-42.2\%$\\
$0.30$&$0.30$  &5.1670&3.3934&\textbf{2.1357}&3.2281& $-37.1\%$ & $-33.8\%$\\
$0.40$&$0.40$  &6.9669&4.7413&\textbf{3.3622}&4.4760& $-29.1\%$ & $-24.9\%$\\
$0.50$&$0.50$  &8.8318&6.2617&\textbf{4.9075}&5.8595& $-21.6\%$ & $-16.2\%$\\
\bottomrule
\end{tabular}
\caption{Trace-orthogonality norms of the leading BCH error generators on the $4\times4\times2$ torus ($N=96$, $J_s=1$, $J_p=\tfrac12$). At fixed $h_E=0.30$, the advantage of $\mathsf A$ over $\mathsf R_0$ grows from $-13.4\%$ at $h_M=0$ to $-23.8\%$ at $h_M=0.10$ (and from $-24.7\%$ to $-31.6\%$ against the field-centered scheme). At small equal fields $(0.10,0.10)$, $\mathsf A$ reduces the cubic norm by $-50.5\%$ versus field centering and $-48.5\%$ versus $\mathsf R_0$; at the main-text toric-code quench point $(0.30,0.30)$, the reductions remain $-37.1\%$ and $-33.8\%$, respectively.}
\label{tab:S2}
\end{table}

The trends in \cref{tab:S2} match \cref{sec:S-outer} quantitatively: as $h_M$ turns on at fixed $h_E=0.3$, the advantage of $\mathsf A$ over $\mathsf R_0$ grows rapidly. At small equal fields $(0.1,0.1)$, where the linear-in-field $J^2h$ terms dominate, $\mathsf A$ cuts the cubic norm roughly in half relative to both alternatives; at the toric-code quench point $(0.3,0.3)$ of the main text, $\mathsf A$ still achieves a reduction of more than one-third against both the field-centered scheme and $\mathsf R_0$. By periodic symmetry, $\mathsf B$ and $\mathsf R_1$ give identical trace norms to $\mathsf A$ and $\mathsf R_0$ on this torus.

We also obtain closed-form polynomials for the squared-norm differences between schemes. Setting $x=h_M^2$, \cref{tab:S3} lists these exact expressions along both field lines. Both gaps remain strictly positive across $0<h_E=h_M\le0.5$ and across $h_E=0.3$ with $0\le h_M\le0.1$. On the equal-field ray, higher-order $Jh^2$ contributions eventually reverse the ordering above the strong-field crossover noted in \cref{tab:S3}, so the advantage of $\mathsf A$ should not be extrapolated to arbitrarily large fields.

\begin{table}
\centering
\small
\begin{tabular}{@{}lcc@{}}
\toprule
Field line & $C_{\mathsf R_0}^2-C_{\mathsf A}^2$ & $C_F^2-C_{\mathsf R_0}^2$\\
\midrule
$h_E=h_M$ & $x(236-452x)/3$ & $x(25+124x+40x^2)/3$\\[2pt]
$h_E=0.3$ & $123/250+(1779/25)x-128x^2$
          & $321/500+(6177/1250)x+(24/25)x^2$\\
\bottomrule
\end{tabular}
\caption{Exact squared-norm difference polynomials in $x=h_M^2$ on the $4\times4\times2$ torus ($N=96$, $J_s=1$, $J_p=\tfrac12$). Along the equal-field ray $h_E=h_M=h$, $C_{\mathsf R_0}^2-C_{\mathsf A}^2$ remains positive below the strong-field crossover $h=\sqrt{59/113}\simeq 0.723$, where higher-order $Jh^2$ terms reverse the ordering.}
\label{tab:S3}
\end{table}

\subsection{Resonant processes}
\label{sec:S-resonant}

The analysis above concerns off-resonant processes that create or annihilate excitations ($\Delta\neq0$). The field also induces resonant processes that conserve the stabilizer energy ($\Delta=0$), namely a charge hopping across a link and a flux loop deforming at a corner. For these processes, \cref{eq:quad-Q} gives $\mathcal R_F=1$, so the field-centered scheme is exact at linear order, whereas the partition-centered scheme yields $\mathcal R_P=\cos y$ with $y=\Delta_{\rm out}\delta/2$.

Because partition $\mathsf A$ contains one star of every link, every hop moves a charge between a star in $\mathsf A$ and a star outside it, giving $\Delta_{\rm out}=\pm2J_s$ and reducing the hopping amplitude to
\begin{equation}
  h_M\to h_M\cos(J_s\delta),
\end{equation}
a few-percent suppression for $\delta\le0.4$ (see \cref{tab:S1} for explicit values). Likewise, a corner move of a flux loop is reduced by $\cos(J_p\delta)$ whenever exactly one of the two exchanged plaquettes lies in the outer block, which for $J_p=\tfrac12$ is at most a $2\%$ effect at $\delta=0.4$.

For quenches from the toric code ground state we expect this reduction to be subleading: a charge can only hop after the field has created it, so resonant processes enter observables at higher order in the fields. Over the circuit depths considered here ($N\lesssim7$), they are therefore outweighed by the error of the field-centered scheme in the creation amplitudes. The suppression of resonant amplitudes becomes relevant instead for initial states that already contain charges or flux loops—which start moving in the very first step—or for circuits long enough that the error in resonant amplitudes, which accumulates linearly in time, overtakes the bounded error in the off-resonant ones.

\begin{figure}
  \centering
  \includegraphics[width=0.99\linewidth]{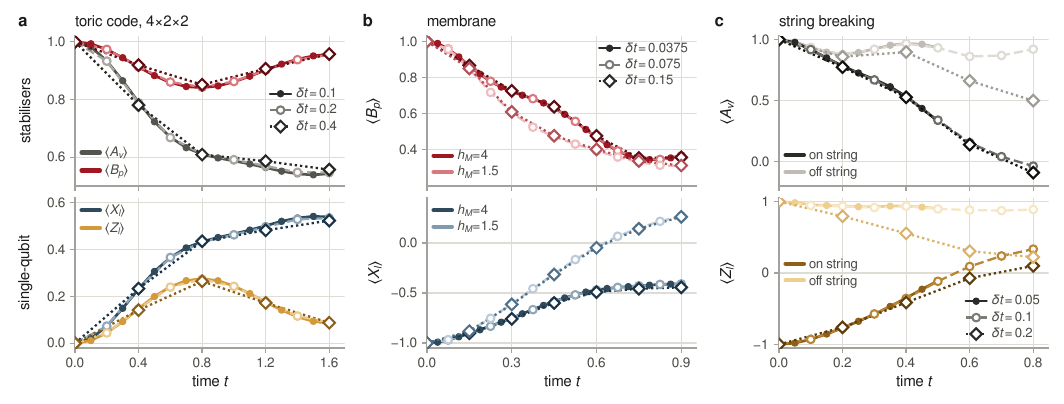}
  \caption{Comparison of different Trotter step choices for the three types of quenches discussed in the main text. The largest Trotter step in each panel is the one adopted for the hardware runs. Data comes from noiseless circuit emulation, performed through the \texttt{quimb} library as detailed at the end of \ref{supsec:trotter_analysis}. For the toric code quenches in panel \textbf{\textsf{a}}, the analysis is done for a smaller $4\times2\times2$ periodic system, as MPS emulation of the larger system circuit is prohibitive.} 
  \label{supfig:trotter_comparison}
\end{figure}

\subsection{Trotter error analysis through noiseless circuit simulations} 
To obtain noiseless digitized-circuit reference benchmarks at system sizes beyond dense statevector simulation, we simulate the exact compiled gate sequences as pure-state matrix product states (MPS) using \texttt{quimb}~\cite{gray2018quimb}, accelerated on NVIDIA CUDA GPUs model \texttt{A40}, \texttt{A100}, \texttt{H100} and \texttt{H200} via a \texttt{CuPy}/\texttt{PyTorch} array backend dispatched through \texttt{autoray}. All one- and two-qubit gates are evolved sequentially using swap-and-split contraction: non-adjacent two-qubit gates across the one-dimensional MPS ordering are routed via local swap networks and split by singular-value decomposition (SVD) routine of \texttt{cuSOLVER}, truncating each bond to a maximum bond dimension $\chi_{\max}$ while discarding singular values whose relative squared-weight sum lies below a cutoff $\epsilon$ (e.g., $\epsilon = 10^{-10}\text{--}10^{-12}$). The double precision \texttt{FP64} \texttt{complex128} is used and $\chi_{\max}$ is varied to verify numerical convergence. For the TC quench, the convergence is reached at $\chi=2048$ with peak VRAM of $9.42$ GiB. The expectation values are evaluated by contracting overlaps $\langle\psi|\hat{P}|\psi\rangle / \langle\psi|\psi\rangle$ directly as well as by Born shot sampling. 

Noiseless emulation is used to determine an appropriate Trotter step for each of the hardware runs discussed in the main text. Results are shown in \cref{supfig:trotter_comparison}, where the largest Trotter step in each panel corresponds to the one used in the hardware runs. For the toric code quenches the analysis is done for a smaller $4\times2\times2$ periodic system, as MPS emulation of the larger system circuit is prohibitive. The techniques described in \cref{supsec:classical_sim} were not used in this analysis.

\begin{figure}
  \centering
  \includegraphics[width=\linewidth]{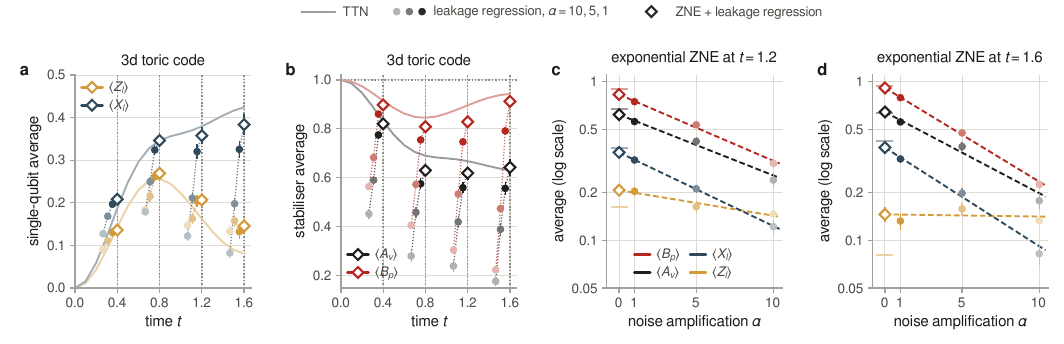}
  \caption{Zero-noise extrapolation of the $3$d toric-code quench.
\textbf{\textsf{a}},~Single-qubit averages $\langle \hat Z_l\rangle$ and $\langle \hat X_l\rangle$. \textbf{\textsf{b}},~Stabiliser averages $\langle \hat A_v\rangle$ and $\langle \hat B_p\rangle$.
Small filled circles are leakage-regressed values at noise amplification $\alpha = 10, 5, 1$ (light to dark), drawn slightly to the left of each stroboscopic time for visibility and joined by a dotted line to the zero-noise estimate.
Solid lines: continuous-time CA-TTN at bond dimension $\chi = 256$.
\textbf{\textsf{c}},\textbf{\textsf{d}},~Extrapolation itself at $t = 1.2$ and $t = 1.6$ respectively. Circles are leakage-regressed averages versus $\alpha$ (log scale), dashed lines the weighted fits $\ln|P(\alpha)| = c_0 + c_1\alpha$, diamonds the extrapolated values at $\alpha = 0$, and short horizontal bars the CA-TTN values.} 
  \label{supfig:ZNE}
\end{figure}

\section{Details on the Hardware Runs}
\label{supsec:Hard-Circ}
In this section we provide technical details for all the hardware runs discussed in the main text. These include the state preparation circuits, the choice of trotter step, and post-selection and noise mitigation schemes. Continuous-time classical simulation are performed with the help of the tensor-network library \texttt{qtealeaves}. Noiseless circuit emulations, performed with \texttt{quimb} \cite{gray2018quimb} are used whenever possible to determine a suitable Trotter step and validate the quantum circuits. In \cref{tab:circ-res1} and \cref{tab:circ-res2} we summarize the parameters and resources employed by the different runs, used to generate the data in \cref{fig:TC_quench}, \cref{fig:membrane} and \cref{fig:string_breaking}.

\begin{table}[hb]
  \centering
  \setlength{\tabcolsep}{8pt}
  \renewcommand{\arraystretch}{1.25}
  \begin{tabular}{@{} l l l c c c c @{}}
    \toprule
    & & & & \multicolumn{3}{c}{Native gates per circuit} \\
    \cmidrule(l){5-7}
    Lattice & Boundary & Device & Qubits & ZZPhase & 2q depth & PhasedX \\
    \midrule
    $4\times4\times2$ & periodic & Helios & 96 & $512\,n + 176$ & $16\,n + 5$ & $864\,n + 384$ \\
    $4\times4\times2$ & open     & Helios & 64 & $252\,n + 96$  & $15\,n + 5$ & $438\,n + 195$ \\
    \addlinespace
    $6\times4$        & periodic & H2     & 48 & $144\,n + 72$  & $6\,n + 3$  & $288\,n + 144$ \\
    \bottomrule
  \end{tabular}
\caption{Native circuit resources on \texttt{Quantinuum Helios} ($3$d) and \texttt{Quantinuum H2} ($2$d) for $n$ second order Trotter steps, excluding state preparation and readout.}
  \label{tab:circ-res1}
\end{table}

\begin{table}[hb]
  \centering
  \small
  \setlength{\tabcolsep}{5pt}
  \renewcommand{\arraystretch}{1.2}
  \begin{tabular}{@{} l l l cccc cc cc @{}}
    \toprule
    \multicolumn{3}{@{}l}{Setup} & \multicolumn{4}{c}{Couplings} & \multicolumn{2}{c}{Trotter} & \multicolumn{2}{c@{}}{Data} \\
    \cmidrule(r){1-3} \cmidrule(lr){4-7} \cmidrule(lr){8-9} \cmidrule(l){10-11}
    Lattice & Boundary & Initial state & $J_p$ & $J_s$ & $h_M$ & $h_E$ & $n$ & $\delta t$ & Shots & Bases \\
    \midrule
    $4\times4\times2$ & periodic & toric code & 0.5 & 1.0 & 0.3      & 0.3 & 4 & 0.4  & 200 & $X$, $Z$ \\
    $6\times4$        & periodic & toric code & 1.0 & 1.0 & 0.3      & 0.3 & 4 & 0.4  & 100 & $X$, $Z$ \\
    \addlinespace
    $4\times4\times2$ & open     & membrane   & 1.0 & 1.0 & 1.5 & 1.0 & 6 & 0.15 & 200 & $X$ \\
    $4\times4\times2$ & open     & membrane   & 1.0 & 1.0 & 4.0 & 1.0 & 6 & 0.15 & 200 & $X$ \\
    \addlinespace
    $4\times4\times2$ & open     & string     & 1.0 & 2.0 & 1.0      & 4.0 & 4 & 0.2  & 200 & $Z$ \\
    \bottomrule
  \end{tabular}
  \caption{Quench parameters and collected data for each experimental protocol.}
  \label{tab:circ-res2}
\end{table}

\begin{figure}
  \centering
  \includegraphics[width=0.99\linewidth]{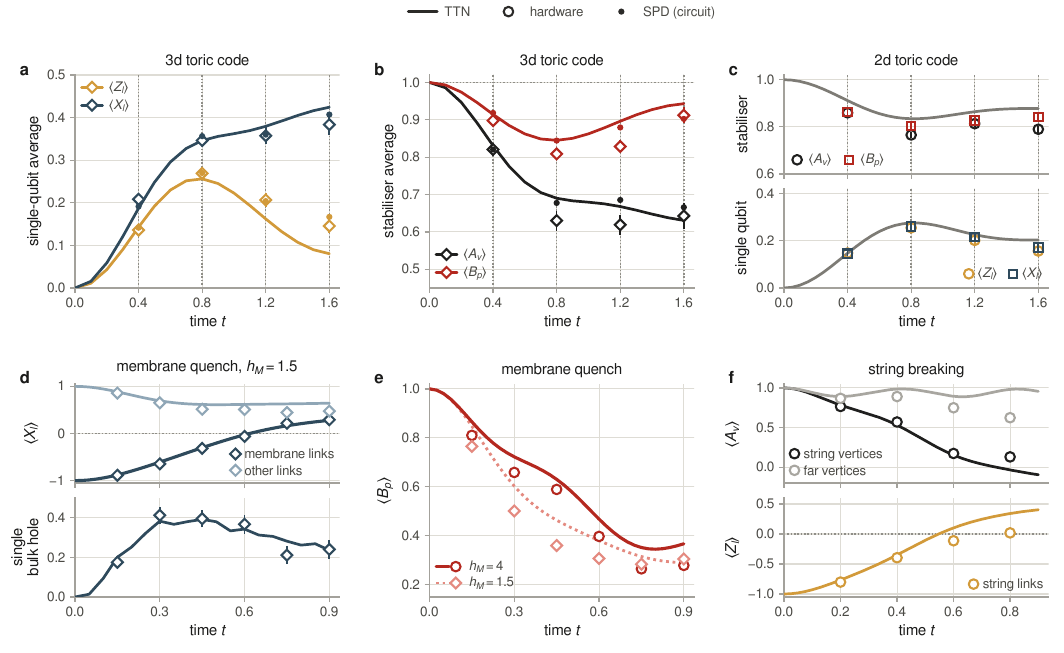}
  \caption{Comparison between hardware data and (CA)-TTN simulations, for selected observables relevant to the quenches discussed in the main text. For the $3$d toric code quenches we also show SPD circuit simulation data, which provide a better classical estimate in certain regimes (see \ref{supsec:classical_sim} for details). The quench parameters are given in the main text. \textbf{\textsf{a}},\textbf{\textsf{b}},~Quenches of the $3$d toric code initial state, on a $4\times4\times2$ periodic system ($96$ qubits). Hardware data is obtained from ZNE + leakage regression, as explained in \ref{supsec:Hard-Circ}. The continuous curves are Clifford Augmented TTN with bond dimension $\chi=256$. \textbf{\textsf{c}},~Quenches of the $2$d toric code, showing the comparison of leakage-regressed hardware data and TTN for a $6\times4$ periodic system ($48$ qubits). \textbf{\textsf{d}},\textbf{\textsf{e}},~Quenches of an initial product state containing a magnetic membrane, as in \cref{fig:membrane}, for different values of the matter coupling. \textbf{\textsf{f}}, Quench of an initial product state containing an electric string. Membrane and string quenches show leakage-regressed hardware data for $4\times4\times2$ systems with open boundaries ($64$ qubits).} 
  \label{supfig:TTN}
\end{figure}

\subsection*{Measurement protocol}
For magnetic basis readout in 3$D$ quenches, we have performed the following basis rotation $X\rightarrow Z$ to avoid measurement bias between $X$ and $Z$ incurred by the dominant noise channels $ZI$ and $IZ$ brought by the $R_{ZZ}$ native entangling gates. 
For companion $2$d quenches, observables are averaged $50/50$ over direct circuits and basis-rotated circuits that interchange $X$ and $Z$ readouts.
\subsection*{Toric code quenches}
\paragraph{State preparation:} We prepare the toric-code ground state in the sector $W_x=W_y=W_z=+1$ with a Clifford circuit acting on $|\uparrow\rangle^{\otimes N}$, which already satisfies $\hat A_v=+1$. The remaining stabilizers are fixed by $k=65$ independent $\hat X$-type generators: 42 plaquettes, 7 four-link Wilson loops, and the 16 two-link Wilson loops along the short $\hat z$ direction. Each generator is assigned a qubit that belongs to no earlier generator. A Hadamard on this qubit, followed by CNOTs onto the other links of the generator, fixes the generator to $+1$. The number of Hadamards is the minimum possible, since CNOTs only permute basis states and the state is a superposition of $2^k$ of them. The number of CNOTs equals the total weight of the generators minus $k$, here 163. This is the minimum for this construction, since the only stabilizers shorter than four links are the 16 two-link loops. The resulting circuit has two-qubit gates depth $8$.

\paragraph{Trotterized circuit:} The Trotterized circuit is constructed following the general strategy explained in \cref{supsec:quantum_circuit}. The Trotter step $\delta t=0.4$ is selected after a noiseless circuit emulation analysis performed on the smaller $4\times2\times2$ periodic system, as the full-size circuits are prohibitively expensive to simulate classically. As shown in \cref{supfig:trotter_comparison}\textbf{a}, all the observables agree with the finer $\delta t$ results.

\paragraph{Zero-noise extrapolation.}
To mitigate incoherent two-qubit gate errors without adding extra entangling gates, we perform zero-noise extrapolation (ZNE)~\cite{temme2017error,li2017efficient,endo2018practical,kandala2019error,cai2023quantum} via probabilistic Pauli-error insertion~\cite{kim2023evidence,haghshenas2026digital}. Within each hardware job on \texttt{Helios-1}, we interleave readout bases ($Z$ and $X$) shot-by-shot across three effective two-qubit Pauli noise scale factors $\alpha \in \{1, 5, 10\}$ ($200$ shots per setting), amplifying the native two-qubit depolarizing error rate via probabilistic Pauli-noise injection while canceling slow calibration drift across settings. For each stabilizer or link parity $P(\alpha) \in \{\langle \hat{A}_v \rangle, \langle \hat{B}_p \rangle, \langle \hat{Z}_l \rangle, \langle \hat{X}_l \rangle\}$, we exploit the exponential decay of expectation values under stochastic Pauli noise~\cite{endo2018practical,haghshenas2026digital} by performing a weighted linear least-squares fit to $\ln |P(\alpha)| = c_0 + c_1 \alpha$ (weighted by the inverse log-error $|P(\alpha)| / \sigma_P(\alpha)$, with a weighted linear fit on the unscaled observables computed as a cross-check) and extrapolating to the noiseless limit $P(0) = \mathrm{sgn}[P(1)]\,e^{c_0}$, which is then mapped back to the normalized defect densities ($e$, $m$) and string/membrane link occupations. Statistical uncertainties are propagated non-parametrically by applying a delete-one jackknife over the shots within each $\alpha$ group and summing the resulting jackknife variances in quadrature across the independent $\alpha$ settings.

\paragraph{Leakage regression:} To suppress population leakage out of the $^{137}\mathrm{Ba}^+$ computational subspace and avoid the sampling overhead of hard zero-leakage post-selection, we apply zero-noise regression (ZNR) on heralded leakage counts, leveraging \texttt{Helios-1}'s native ternary leakage-detecting readout (returning $r_i^{(s)} \in \{0, 1, 2\}$ for qubit $i$ in shot $s$ via $D$-state shelving)~\cite{Ransford2026Helios,stricker2020experimental,kang2023quantum}. On our 96-qubit circuits, simply omitting observable terms touching a heralded leaked qubit leaves a positive residual bias since mid-circuit leakage events propagate correlated errors onto neighboring unleaked qubits during subsequent two-qubit gates whereas discarding every shot with $n_{\mathrm{leak}} > 0$ rejects over $90\%$ of shots by $k = 4$ Trotter steps. Following Ref.~\cite{haghshenas2026digital}, we instead retain all shots: for each readout basis and noise scale $\alpha$, we evaluate the per-shot spatial mean $y^{(s)}$ over all unleaked terms together with the shot's total heralded leak count $n_{\mathrm{leak}}^{(s)} = \sum_i \delta_{c_i^{(s)},2}$, fit an ordinary least-squares linear model $y^{(s)} = \beta_0 + \beta_1 n_{\mathrm{leak}}^{(s)}$ across shots, and take the zero-leakage intercept $\hat{\beta}_0$ ($n_{\mathrm{leak}} = 0$) as the leakage-mitigated observable at that $\alpha$. Delete-one jackknife resampling of this regression is then passed sequentially into the $\alpha \to 0$ exponential parity ZNE estimator, removing both heralded leakage propagation and computational-subspace two-qubit Pauli noise in a unified pipeline.

\paragraph{$2$d quenches:} The circuit construction is followed from \cite{Xu2026Glueballs} and we further employ a Pauli frame tracking scheme to reduce the coherent $\hat Z$ error. In contrast to the heralded leakage detection performed on \texttt{Helios-1}, we used the ancilla-based leakage detection gadget \cite{Moses2023} with 8 ancilla qubits for leakage detection on \texttt{H2-2} and 67 shots out of a total of 100 shots for the last time step survived the leakage detection.

\paragraph{Comparison with continuous time tensor-network simulations:} In \cref{supfig:TTN}\textbf{a},\textbf{b} we show a comparison between hardware observables extracted from the ZNE + leakage regression analysis, and  classical results obtained through CA-TTN and SPD. As explained in \cref{supsec:classical_sim}, however, both continuous-time classical methods have convergence issues at the later times, and cannot provide an exact benchmark. SPD circuit simulations, on the other hand, converge well even at $t_{\text{max}}=1.6$. \cref{supfig:ZNE} shows the details of the ZNE procedure. Single qubit observables show good agreement with the classical predictions, and follow the correct trend even before applying the error mitigation scheme. As expected, the stabilizers are significantly more affected by hardware noise and error mitigation is crucial to recover the correct physical picture. In \cref{supfig:TTN}\textbf{c} we show the same observables for the $2$d quenches. In this case leakage-regressed hardware observables agree well with the tensor-network data without the ZNE scheme.

\subsection*{Membrane dynamics quenches:}
\paragraph{State preparation:} Magnetic membranes are defined as eigenstates of the $\hat X$ operator, which is off-diagonal in the computational basis, with eigenvalue $-1$. The initial register for this experiment consists of $64$ qubits in the $|\uparrow\rangle$ state. A layer of single-qubit Hadamard gates is applied to rotate all the qubits to the $|\rightarrow\rangle$ state. Subsequently, $\hat Z$ gates are applied to the $16$ qubits corresponding to the links spanning the membrane, to obtain the desired initial state.
\paragraph{Trotterized circuit:} The Trotterized circuit is constructed following the general strategy explained in \cref{supsec:quantum_circuit}. Noiseless circuits are simulated classically for different Trotter steps, as shown in \cref{supfig:trotter_comparison}\textbf{b}. Based on this analysis, we choose $\delta t=0.15$ for the hardware runs. 

\paragraph{Comparison with continuous time tensor-network simulations:} \cref{supfig:TTN}\textbf{d},\textbf{e} compares leakage-regressed hardware data (without ZNE) with tensor-network results. On the membrane links, $\langle X_\ell\rangle$ agrees well with the TTN at all stroboscopic times, and so does the probability of a single hole in the bulk of the membrane. The four-body fluxes $\langle B_p\rangle$ are the most noise-sensitive: they follow the TTN trend but lie $10$-$20 \%$ below it.

\subsection*{String breaking quenches}
\paragraph{State preparation:} In the $\hat Z$ (electric) basis strings are eigenstates of the $\hat Z$ operator with eigenvalue $-1$. State preparation therefore simply consists in the application of $\hat X$ gates to the $7$ individual qubits forming the string, as shown in the inset of \cref{fig:string_breaking}\textbf{a}. 
\paragraph{Trotterized circuit:} The Trotterized circuit is constructed following the general strategy explained in \cref{supsec:quantum_circuit}. Noiseless circuits are simulated classically for different Trotter steps, as shown in \cref{supfig:trotter_comparison}\textbf{c}. We determine that the relatively large $\delta t=0.2$, despite inducing a more sizable Trotter error compared to the other quenches, is a good compromise to optimize the use of hardware resources. 
\paragraph{Comparison with continuous time tensor-network simulations:} As shown in \cref{supfig:TTN}\textbf{f}, the leakage-regressed hardware results contain an excess of background charges due to noise and partly, as already predicted by \cref{supfig:trotter_comparison}\textbf{c}, Trotter error. This is caused by the fact that a single bit flip in the $\hat Z$ basis --the most common type of hardware noise-- creates two spurious $\Zt$ charges. Instead of considering the charge excess across the whole system, which grows extensively and eventually dominates even for moderate noise, we compute the particle density on the sites touched by the string. This observable is robust to both noise and Trotter error, and shows excellent agreement with the tensor-network data up until the latest stroboscopic time, where it starts deviating.

\end{document}